\documentclass[11pt,a4paper]{article}

\pdfoutput=1 
\usepackage{jheppub}
\usepackage[capitalise]{cleveref} 
\usepackage{amsfonts, amsmath, amssymb, latexsym}
\usepackage{enumitem}
\usepackage{colortbl,bm,booktabs,multirow}
\usepackage{comment}
\usepackage{float} 

\usepackage[normalem]{ulem}
\usepackage[dvipsnames]{xcolor}

\usepackage{hyperref}
\usepackage{fontawesome5}

\definecolor{alizarin}{rgb}{0.82, 0.1, 0.26}

\newcommand{\GWB}{SGWB}
\newcommand{\GWBs}{SGWBs}
\newcommand{\SIGWAY}{\texttt{SIGWAY}}
\newcommand{\ini}{\mathrm{in}}

\def\be{\begin{equation}}
\def\ee{\end{equation}}

\def\bea{\begin{eqnarray}}
\def\eea{\end{eqnarray}}

\makeatother

\title{Scalar-induced gravitational waves as a probe of the pre-BBN expansion history: a LISA forecast}

\author[a]{Aya Ghaleb,}
\author[b]{Jonas El Gammal,} 
\author[c,d]{Gabriele Franciolini,}
\author[e]{Theodoros Papanikolaou,}
\author[f]{Mauro Pieroni}
\author[a]{and Ivonne Zavala}

\affiliation[a]{Physics Department, Swansea University, Swansea, SA2 8PP, United Kingdom}
\affiliation[b]{Laboratory of High Energy and Computational Physics, National Institute of Chemical Physics and Biophysics, R\"avala pst.~10, 10143 Tallinn, Estonia}
\affiliation[c]{Dipartimento di Fisica e Astronomia ``G.~Galilei'', Universit\`a degli Studi di Padova, Via Marzolo 8, 35131 Padova, Italy}
\affiliation[d]{INFN, Sezione di Padova, Via Marzolo 8, 35131 Padova, Italy}

\affiliation[e]{Laboratory of Theoretical and Computational Physics, Department of Physics, University of Patras, 26504 Patras, Greece}
\affiliation[f]{Instituto de Estructura de la Materia (IEM), CSIC, Serrano 121, 28006 Madrid, Spain}

\abstract   {
Second-order gravitational waves (GWs) induced by primordial curvature perturbations carry  information about both the primordial spectrum and the thermal history of the Universe during their production. 
The Laser Interferometer Space Antenna (LISA) offers a unique opportunity to probe this information at small primordial scales. While most forecasts assume radiation domination (RD), the expansion history before Big Bang Nucleosynthesis remains largely unconstrained. We extend the \SIGWAY\ code to production during epochs of constant equation of state and develop \texttt{SIGWKernels} to compute the effect of a finite-duration transition from early matter to radiation domination on the GWs. We perform state-of-the-art Bayesian inference forecasts on mock LISA data to investigate joint reconstruction of primordial fluctuations and thermal history, including instrumental noise and astrophysical foregrounds. We find that a constant equation of state is degenerate with the primordial peak position, unless the signal tails are resolved. For transitions of finite duration, in which early matter domination ends gradually, the transition scale can be tightly constrained under the adopted source assumptions, while the transition speed remains correlated with primordial-spectrum parameters and becomes poorly constrained as the response approaches the instantaneous-transition limit. We finally consider a spectator-curvaton scenario with a slower transition, illustrating the dependence of thermal-history reconstruction on the signal model and the spectral features accessible to LISA.

\medskip
\vspace*{5pt}
\noindent\textbf{GitHub:}
~\href{https://github.com/jonaselgammal/SIGWAY}{\faGithub\;SIGWAY}
~\href{https://github.com/ayagh19/SIGWKernels}{\faGithub\;SIGWKernels}.

}

\begin{document}

\maketitle

\section{Introduction}
\label{sec:intro}

Gravitational waves (GWs) offer a unique window into the primordial Universe. Besides signals from individual astrophysical sources, cosmological processes can generate a stochastic GW background (\GWB) that, owing to the weak interaction of GWs with matter, carries information about cosmic epochs inaccessible to electromagnetic observations. In particular, amplified primordial scalar perturbations induce a GW background through second-order gravitational interactions, usually called scalar-induced GWs (SIGWs)~\cite{Tomita:1975kj,Matarrese:1993zf,Matarrese:1997ay,Mollerach:2003nq} (see~\cite{Domenech:2021ztg} for a review). SIGWs provide an indirect probe of primordial fluctuations on scales far smaller than those directly accessed by cosmic microwave background (CMB) and large-scale structure (LSS) experiments~\cite{Ananda:2006af,Assadullahi:2009jc,LISACosmologyWorkingGroup:2025vdz}.

Notably, the SIGW spectrum depends on both the nature and the statistical properties of primordial fluctuations~\cite{Gangui:1993tt,Matarrese:2000iz,Bartolo:2001cw,Maldacena:2002vr,Bartolo:2004if,Chen:2010xka,Byrnes:2010em,Wands:2010af,Renaux-Petel:2015bja,Achucarro:2022qrl,Liu:2023ymk}, as well as on the thermal state of the Universe at the time of GW production~\cite{Domenech:2019quo,Inomata:2019ivs,Inomata:2019zqy,Domenech:2020kqm,Witkowski:2021raz,Domenech:2025ffb}. The same enhanced scalar perturbations can also collapse to form primordial black holes (PBHs)~\cite{Zeldovich:1967lct,Hawking:1971ei,Carr:1974nx,Carr:1975qj,Chapline:1975ojl}, one of the most viable non-particle dark-matter candidates in some mass range \cite{Bartolo:2018evs,Green:2020jor,Byrnes:2025tji,LISACosmologyWorkingGroup:2023njw}. An observed SIGW signal will therefore inevitably encode information about both the primordial fluctuations and the subsequent expansion history of the Universe, making the latter essential to its interpretation. The cosmic evolution before Big Bang Nucleosynthesis (BBN) is much less tightly constrained than during BBN or at later times. Within the standard gravitational and particle-physics framework, observed light-element abundances constrain the expansion rate during nucleosynthesis to be close to that of a radiation-dominated Universe, but do not establish radiation domination throughout the preceding evolution. This interval can span many orders of magnitude in energy between the end of inflation and BBN~\cite{Allahverdi:2020bys,Batell:2024dsi}.

Departures from radiation domination are well motivated. An early matter-dominated (eMD) era can arise when a sufficiently abundant, long-lived non-relativistic species, or a scalar condensate oscillating about an approximately quadratic minimum, dominates the energy density before decaying into radiation~\cite{Giudice:2000ex,DEramo:2019tit,Allahverdi:2020bys}. Conversely, a component with $w>1/3$ redshifts faster than radiation and can dominate at earlier times~\cite{DEramo:2017gpl}. A particularly well-motivated example is kination, with $w\simeq1$, in which the kinetic energy of a canonical scalar dominates, including scenarios involving a rotating axion field~\cite{Gouttenoire:2021jhk,Co:2021lkc}.

Both matter-like and stiff epochs can arise naturally in string compactifications. Moduli are ubiquitous and often have Planck-suppressed couplings, allowing displaced moduli to be long-lived and to dominate the energy density before their decay reheats the Universe~\cite{Coughlan:1983ci,Green:1997pr,Kane:2015jia,Cicoli:2023opf}. In concrete constructions, notably the Large Volume Scenario, the volume modulus can roll down a steep exponential potential after inflation, driving an epoch of kination. This can be followed by a scaling phase and, once the modulus oscillates about its minimum, an era of moduli domination before reheating~\cite{Conlon:2022pnx,Cicoli:2023opf,Apers:2024ffe}. Such histories can involve trans-Planckian excursions of canonically normalised moduli, motivating their study within a UV-complete framework~\cite{Apers:2024ffe}.

Departures from $w=1/3$ also occur within the Standard Model plasma at the electroweak and QCD crossovers and at $e^{+}e^{-}$ annihilation, where mass thresholds and the trace anomaly break conformal invariance~\cite{Saikawa:2018rcs,Hajkarim:2019nbx,Abe:2020sqb,Franciolini:2026ner}. These time-dependent departures can leave characteristic features in the SIGW spectrum, but require a dedicated numerical treatment of the production process \cite{Franciolini:2026ner,Du:2026oim}.

Since the SIGW spectrum depends on the equation of state at the time the scalar modes re-enter the horizon, SIGWs offer a direct probe of these epochs~\cite{Domenech:2019quo,Domenech:2021ztg}. 

The expansion history also modifies the oscillatory signatures
imprinted on the SIGW spectrum by localised features in the
primordial spectrum, in a way that depends on both $w$ and
the propagation speed of scalar fluctuations~\cite{Witkowski:2021raz}.
The prospects for detecting such signatures with LISA were
studied in~\cite{Fumagalli:2021dtd}.

A Bayesian reconstruction of both the curvature power spectrum and a constant equation of state from SIGW data was presented in~\cite{Ghaleb:2025xqn}, while joint constraints on $w$ and the reheating scale have been derived from the NANOGrav 15-year data under a SIGW interpretation~\cite{Yang:2026rwq} (see also~\cite{Domenech:2024rks} for PTA constraints on $w$).

In the eMD case, the SIGW signal depends crucially on how matter domination ends. For a sufficiently rapid transition, SIGW production is enhanced, with a resonant spectral feature in the instantaneous-transition limit~\cite{Inomata:2019ivs}. On the other hand, GW production is strongly suppressed for a gradual transition, owing to the decay of the scalar source and to cancellations between tensor contributions generated at different times~\cite{Inomata:2019zqy}. Ref.~\cite{Pearce:2023kxp} interpolated between these two regimes by introducing a phenomenological, time-dependent decay rate with a hyperbolic-tangent profile and numerically evolving the background, scalar perturbations and tensor Green functions. They showed that the transition dynamics can substantially alter both the amplitude and the shape of the SIGW spectrum even in the intermediate regimes.

These spectral signatures motivate investigating whether future space-based GW observations can jointly constrain primordial fluctuations and the pre-BBN expansion history. The Laser Interferometer Space Antenna (LISA)~\cite{LISA:2017pwj}, adopted by ESA in January 2024 and scheduled for launch in the mid-2030s~\cite{Colpi:2024xhw}, will open the millihertz band to GW observations. Its three spacecraft, flying in a triangular formation with arms of $2.5$ million kilometres, will observe a rich population of sources, including mergers of massive black-hole binaries, extreme mass-ratio inspirals, stellar-mass black-hole binaries far from coalescence and tens of thousands of white-dwarf binaries in our Galaxy~\cite{LISA:2022yao,Colpi:2024xhw}, with implications that extend from astrophysics to fundamental physics~\cite{LISA:2022kgy}. For cosmology, LISA will be sensitive to \GWBs, sourced by physics at energies  above the TeV  scale, beyond the reach of colliders, with well-studied examples including inflationary scenarios, first-order phase transitions, cosmic strings and SIGWs~\cite{Maggiore:2007ulw,Guzzetti:2016mkm,Caprini:2018mtu,Bartolo:2016ami,LISACosmologyWorkingGroup:2022jok,Caprini:2024hue,LISACosmologyWorkingGroup:2024hsc,Blanco-Pillado:2024aca,LISACosmologyWorkingGroup:2025vdz}.

LISA will be a signal-dominated instrument: at any given time, its data will contain many overlapping resolvable signals, the confusion foregrounds from unresolved galactic and extragalactic binaries~\cite{LISA:2022yao,Babak:2023lro}, and an instrumental noise whose level is not known a priori. Resolvable signals will be handled by a global fit, in which all source classes and the noise are modelled iteratively~\cite{Cornish:2005qw,Vallisneri:2008ye,MockLISADataChallengeTaskForce:2009wir,Littenberg:2023xpl,Strub:2024kbe,Katz:2024oqg,Deng:2025wgk}, and the \GWB\ must then be disentangled\footnote{As a further complication, a loud background can jeopardise the recovery of the individual astrophysical sources~\cite{Braglia:2024siw}.} from noise and foregrounds in what remains~\cite{Rosati:2024lcs}. Since the noise and foregrounds are not known a priori, and in most cases their properties can resemble a cosmological \GWB, this separation is not a trivial task. Several strategies have been developed for it, from agnostic reconstructions of the spectrum~\cite{Karnesis:2019mph,Caprini:2019pxz,Pieroni:2020rob,Flauger:2020qyi,Boileau:2020rpg,Baghi:2023qnq,Pozzoli:2023lgz,Dimitriou:2023knw} to methods that exploit anisotropies~\cite{LISACosmologyWorkingGroup:2022kbp} or polarisation~\cite{Domcke:2019zls}.

In this work, we focus on the spectral reconstruction of the \GWB\ using the \texttt{SGWBinner} code~\cite{Caprini:2019pxz,Flauger:2020qyi}, which implements both agnostic and template-based reconstructions. The code has been used by the LISA Cosmology Working Group to build template banks and forecast LISA's reach for first-order phase transitions~\cite{Caprini:2024hue}, cosmic strings~\cite{Blanco-Pillado:2024aca}, inflationary backgrounds~\cite{LISACosmologyWorkingGroup:2024hsc} and, via the \SIGWAY\ code, SIGWs~\cite{LISACosmologyWorkingGroup:2025vdz}. We extend the \SIGWAY\ code to thermal histories departing from radiation domination, with the aim of determining what LISA can infer about both primordial fluctuations and the early thermal history. We consider two scenarios: production during an epoch of constant equation of state $w$, for which the response is analytic, and finite-duration transitions from eMD to radiation domination.

To this end, we develop \texttt{SIGWKernels}, a \texttt{C++} code that facilitates the numerically demanding evaluation of the SIGW kernel through finite-duration eMD--RD transitions, adopting the decay prescription of Ref.~\cite{Pearce:2023kxp}. The solver evolves the background, scalar perturbations and tensor propagator through the transition, combining numerical evolution with analytical radiation-era continuations, where the latter is applicable. We integrate it with \SIGWAY\ and the \texttt{SGWBinner} analysis pipeline to perform joint Bayesian inference on the transition parameters and the primordial curvature power spectrum.

The paper is structured as follows. In \cref{sec:SIGW} we review the general formalism of SIGWs. In \cref{sec:sk-finite-transition} we present the thermal histories considered, namely constant-$w$ epochs and finite eMD--RD transitions. \Cref{sec:sk-numerics} describes the numerical evaluation of the corresponding kernels. In \cref{sec:LISA_inference} we describe the mock LISA data, the noise and foreground models and the inference procedure. We present our results in \cref{sec:results}, including a spectator-curvaton benchmark setup whose model details are collected in \cref{app:curvaton}, and conclude in \cref{sec:conclusions}. Supporting material is collected in the appendices.

\section{Scalar-induced gravitational waves: general formalism}\label{sec:SIGW}

In this section, we review the general formalism to compute SIGWs following the conventions of~\cite{LISACosmologyWorkingGroup:2025vdz}. We first introduce the perturbed metric and the initial conditions for the scalar modes (\cref{sec:sigw-setup}), then construct the second-order tensor solution in terms of a kernel that carries all the dependence on the thermal history (\cref{sec:sigw-kernel}), and finally relate it to the present-day GW energy density (\cref{sec:sigw-omega}).

\subsection{Perturbations and initial conditions}\label{sec:sigw-setup}

We assume the background to be a spatially flat FLRW spacetime, with scale factor \(a(\eta)\) and conformal time $\eta=\int \mathrm{d}t/a(t)$. Perturbations are written in conformal Newtonian gauge.  At first order, only scalar modes are retained, and anisotropic stress is neglected, so that $\Phi=\Psi$. At second order, the metric generally contains scalar, vector, and tensor components. For SIGWs, the relevant contribution is the transverse-traceless tensor perturbation $h_{ij}$. Suppressing the perturbative-order labels, the metric can be written as
\begin{equation}
\label{eq:metric}
\mathrm{d}s^2 = a^2(\eta) \left[ -(1+2\Phi)\mathrm{d}\eta^2 + \left( (1-2\Psi)\delta_{ij} +\frac{1}{2}h_{ij} \right) \mathrm{d}x^i \mathrm{d}x^j \right].
\end{equation}
 
 The tensor perturbation can then be expanded in Fourier modes and decomposed into its two polarisation states, denoted by $\lambda=+,\times$ as
\begin{equation}
\label{eq:tensor-fourier}
h_{ij}(\eta,\mathbf{x})= \sum_{\lambda=+,\times} \int\frac{\mathrm{d}^3k}{(2\pi)^{3/2}} \, e^\lambda_{ij}(\mathbf{k}) h^\lambda_{\mathbf{k}}(\eta) e^{i\mathbf{k}\cdot\mathbf{x}},
\end{equation}
where the polarisation tensors satisfy
\begin{equation}
k^i e^\lambda_{ij}(\mathbf{k})=0, \qquad \delta^{ij}e^\lambda_{ij}(\mathbf{k})=0, \qquad e^\lambda_{ij}(\mathbf{k})e^{\lambda'ij}(\mathbf{k}) = \delta_{\lambda\lambda'}.
\end{equation}
Assuming statistical homogeneity, isotropy and parity invariance, the two-point function is diagonal in polarisation, and the two polarisations have equal power. Then, the power spectrum per polarisation $\mathcal P^\lambda_h$ is defined by the ensemble average of their mode amplitudes
\begin{equation}
\label{eq:tensor-power-definition}
\left\langle h^\lambda_{\mathbf{k}}(\eta) h^{\lambda'}_{\mathbf{k}'}(\eta) \right\rangle = \delta_{\lambda\lambda'} \delta^3(\mathbf{k}+\mathbf{k}') \frac{2\pi^2}{k^3} \mathcal{P}^\lambda_h(\eta,k).
\end{equation}

\noindent We therefore write $\mathcal{P}^+_h=\mathcal{P}^\times_h=\mathcal{P}_h$. The curvature power spectrum is defined by
\begin{equation}
\label{eq:curvature-power-definition}
\left\langle \zeta_{\mathbf{q}} \zeta_{\mathbf{q}'} \right\rangle = \delta^3(\mathbf{q}+\mathbf{q}') \frac{2\pi^2}{q^3} \mathcal{P}_{\zeta}(q).
\end{equation}

Let $\eta_\ini$ denote an initial time at which the relevant scalar modes are well outside the horizon and the background is well described by a perfect fluid whose equation-of-state parameter is approximately constant, $w\simeq w_\ini$. For the adiabatic growing mode, the initial Newtonian potential is related to the curvature perturbation by~\cite{Mukhanov:2005sc}
\begin{equation}
\label{eq:initial-phi-zeta}
\Phi_{\mathbf{q}}(\eta_\ini) = C_\ini\zeta_{\mathbf{q}}, \qquad C_\ini \equiv \frac{3(1+w_\ini)}{5+3w_\ini}.
\end{equation}
The subsequent evolution of the potential is described by a transfer function normalised to its initial value:
\begin{equation}
\label{eq:potential-transfer}
\Phi_{\mathbf{q}}(\eta) = T_{\Phi}(q,\eta;\eta_\ini) \Phi_{\mathbf{q}}(\eta_\ini), \qquad T_{\Phi}(q,\eta_\ini;\eta_\ini)=1.
\end{equation}

\subsection{Second-order tensor modes and the SIGW kernel}\label{sec:sigw-kernel}

At second order in perturbations, each tensor polarisation obeys
\begin{equation}
\label{eq:tensor-eom}
h_{\mathbf{k}}^{\lambda\prime\prime}(\eta) + 2\mathcal{H}(\eta) h_{\mathbf{k}}^{\lambda\prime}(\eta) + k^2h_{\mathbf{k}}^\lambda(\eta) = 4S^\lambda_{\mathbf{k}}(\eta),
\end{equation}
where $\mathcal{H}=a'/a$ is the conformal Hubble parameter and a prime denotes a derivative with respect to the conformal time. The source \(S^\lambda_{\mathbf{k}}\) is quadratic in the first-order scalar perturbations. Consequently, a tensor mode with wavevector $\mathbf{k}$ is sourced by pairs of scalar modes with wavevectors $\mathbf{q}$ and $\mathbf{k}-\mathbf{q}$. Their magnitudes relative to $k$ are parameterised by
\begin{equation}
\label{eq:scalar-momentum-ratios}
v \equiv \frac{q}{k}, \qquad u \equiv \frac{\lvert\mathbf{k}-\mathbf{q}\rvert}{k}.
\end{equation}
Therefore, the two scalar modes have wavenumbers $vk$ and $uk$.

The source term for each polarisation $\lambda$ is obtained by projecting the quadratic scalar source onto the corresponding transverse-traceless polarisation tensor and reads as
\begin{equation}
\label{eq:projected-scalar-source}
S^\lambda_{\mathbf{k}}(\eta) = \int \frac{\mathrm{d}^3q}{(2\pi)^{3/2}}\, e^{\lambda ij}(\mathbf{k}) q_iq_j\, f_{\mathrm{src}}(u,v,k,\eta)\, \zeta_{\mathbf{q}} \zeta_{\mathbf{k}-\mathbf{q}}.
\end{equation}
Here $f_{\mathrm{src}}$ collects the deterministic factors associated with the scalar evolution. Introducing the shorthand
\begin{equation}
\label{eq:transfer-shorthand}
T_u(\eta) \equiv T_{\Phi}(uk,\eta;\eta_\ini), \qquad T_v(\eta) \equiv T_{\Phi}(vk,\eta;\eta_\ini),
\end{equation}
for a single effective perfect fluid with negligible anisotropic stress, the source function is recast as
\begin{equation}
\label{eq:source-compact}
f_{\mathrm{src}}(u,v,k,\eta) = C_\ini^2 \left[ 2T_uT_v + \frac{4}{3[1+w(\eta)]}\left(T_u+\frac{T_u'}{\mathcal{H}}\right) \left(T_v+\frac{T_v'}{\mathcal{H}}\right) \right],
\end{equation}
where $w(\eta)\equiv p(\eta)/\rho(\eta)$ is the background equation-of-state parameter, and the primes on $T_u$ and $T_v$ denote derivatives with respect to $\eta$ \cite{Kohri:2018awv}.  In a multi-component system, the source function can acquire additional terms involving relative fluid velocities. We return to this point in \cref{sec:sk-scalars}.

To construct the Green-function solution, the first-derivative damping term is removed by introducing the rescaled tensor variable
\begin{equation}
\label{eq:rescaled-tensor-variable}
h^\lambda_{\mathrm{res},\mathbf{k}}(\eta) \equiv a(\eta)h^\lambda_{\mathbf{k}}(\eta).
\end{equation}
This rescaling absorbs the Hubble-friction term into an effective potential, placing the tensor equation in the forced-oscillator form. The corresponding retarded Green function is defined by
\begin{equation}
\label{eq:greens}
\left[ \partial_\eta^2+k^2-\frac{a''(\eta)}{a(\eta)} \right] G_k(\eta,\bar{\eta}) =\delta(\eta-\bar{\eta}),
\end{equation}
where $\bar{\eta}$ is the time at which the source acts and $\eta$ is the evaluation time. The retarded boundary condition is
\begin{equation}
G_k(\eta,\bar{\eta})=0 \qquad\text{for}\qquad \eta<\bar{\eta}.
\end{equation}

Taking the scalar-induced tensor perturbation and its first derivative to vanish at $\eta_\ini$, the primordial factors can be separated from the retarded solution, leaving the deterministic kernel~\cite{Kohri:2018awv,Espinosa:2018eve}
\begin{equation}
\label{eq:kernel-definition}
I(u,v,k,\eta)=k^2\int_{\eta_\ini}^{\eta} \mathrm{d}\bar{\eta}\, \frac{a(\bar{\eta})}{a(\eta)} G_k(\eta,\bar{\eta}) f_{\mathrm{src}}(u,v,k,\bar{\eta}),
\end{equation}
which encodes the evolution of scalar and tensor perturbations as well as information on the thermal history. Here $f_{\mathrm{src}}$ describes the evolution of the scalar pair with wavenumbers $uk$ and $vk$, while $G_k$ propagates the tensor perturbation generated at $\bar{\eta}$ to the evaluation time $\eta$. Because the kernel is constructed at the amplitude level, contributions generated at different source times are combined before squaring or performing the oscillation average.

With this definition, the tensor perturbation can be written in the compact form
\begin{equation}
\label{eq:tensor-kernel-solution}
h^\lambda_{\mathbf{k}}(\eta) = \frac{4}{k^2} \int \frac{\mathrm{d}^3q}{(2\pi)^{3/2}}\, e^{\lambda ij}(\mathbf{k}) q_iq_j\, I(u,v,k,\eta)\, \zeta_{\mathbf{q}} \zeta_{\mathbf{k}-\mathbf{q}}.
\end{equation}
Substituting \cref{eq:tensor-kernel-solution} into the left-hand side of \cref{eq:tensor-power-definition} expresses the tensor correlator in terms of a four-point function of \(\zeta\). Assuming Gaussian primordial perturbations, Wick’s theorem reduces this to products of scalar two-point functions, yielding factors of \(\mathcal P_\zeta(uk)\mathcal P_\zeta(vk)\). Performing the angular integration and averaging over tensor oscillations, denoted by the overline, gives us the tensor power spectrum for either polarisation reading as~\cite{Kohri:2018awv}
\begin{equation}
\label{eq:spectra}
\overline{\mathcal{P}_h(\eta,k)} = 4 \int_0^\infty \mathrm{d}v \int_{|1-v|}^{1+v}\mathrm{d}u\, \mathcal{G}(u,v)\, \overline{I^2(u,v,k,\eta)} \mathcal{P}_{\zeta}(uk) \mathcal{P}_{\zeta}(vk),
\end{equation}
with
\begin{equation}
\label{eq:geometric-factor}
\mathcal{G}(u,v) \equiv \left[ \frac{ 4v^2-\left(1+v^2-u^2\right)^2}{4uv} \right]^2.
\end{equation}
Each point in the $(u,v)$ domain represents a pair of scalar wavenumber magnitudes contributing to the tensor mode $k$. The integration limits \( |1-v|\leq u\leq1+v \) follow from the triangle inequality for the wavevectors \(\mathbf{k}\), \(\mathbf{q}\), and \(\mathbf{k}-\mathbf{q}\). The factor in square brackets arises from the transverse-traceless projection of the scalar momenta.

\subsection{GW energy density and present-day spectrum}\label{sec:sigw-omega}

Once the scalar source has become negligible and the tensor modes of interest are well inside the horizon, summing the equal contributions from the two polarisation states gives the GW energy density per logarithmic wavenumber interval~\cite{Kohri:2018awv,maggioreGravitationalWaveExperiments2000},
\begin{equation}
\label{eq:gw-energy-density-spectrum}
\frac{\mathrm{d}\rho_{\rm GW}}{\mathrm{d}\ln k} = \frac{M_{\rm Pl}^2}{8a^2(\eta)} k^2\, \overline{\mathcal{P}_h(\eta,k)},
\end{equation}
where $M_{\rm Pl}=(8\pi G)^{-1/2}$ is the reduced Planck mass. Dividing by the total background energy density, $\rho_{\rm tot}(\eta)= \frac{3M_{\rm Pl}^2\mathcal H^2(\eta)}{a^2(\eta)}$, gives the fractional GW energy density per logarithmic wavenumber interval,
\begin{equation}
\label{eq:omega-source-era}
\Omega_{\rm GW}(\eta,k) \equiv \frac{1}{\rho_{\rm tot}(\eta)} \frac{\mathrm{d}\rho_{\rm GW}}{\mathrm{d}\ln k} = \frac{1}{24} \left( \frac{k}{\mathcal H(\eta)} \right)^2 \overline{\mathcal P_h(\eta,k)}.
\end{equation}

The present-day spectrum is obtained by evaluating \cref{eq:omega-source-era} at a reference time \(\eta_f\) during radiation domination. Assuming adiabatic expansion after \(\eta_f\), the freely propagating GW energy density redshifts as radiation, while changes in the relativistic degrees of freedom are accounted for by \(g_*\) and \(g_{*s}\). Therefore, the present-day spectrum is
\begin{equation}
\label{eq:omega-present-day}
\Omega_{{\rm GW},0}(k)h^2 = \Omega_{r,0}h^2 \left( \frac{g_*(T_f)}{g_{*,0}} \right) \left( \frac{g_{*s,0}}{g_{*s}(T_f)} \right)^{4/3} \Omega_{\rm GW}(\eta_f,k),
\end{equation}
where $T_f$ is the radiation temperature at $\eta_f$, and $\rho_{\rm tot}(\eta_f)\simeq\rho_r(T_f)$ has been used. Here, a subscript $0$ denotes evaluation today, and
\begin{equation}
\Omega_{r,0} \equiv \frac{\rho_{r,0}}{\rho_{c,0}}, \qquad \rho_{c,0}\equiv 3M_{\rm Pl}^2H_0^2, \qquad h\equiv \frac{H_0}{100\,{\rm km\,s^{-1}\,Mpc^{-1}}}.
\end{equation}

We further define \(g_{*,0}\equiv g_*(T_0)\) and \(g_{*s,0}\equiv g_{*s}(T_0)\). Using the standard present-day values of $g_{*,0}$ and $g_{*s,0}$, and taking $g_*(T_f)=g_{*s}(T_f)$, this relation becomes~\cite{Domenech:2021ztg,Saikawa:2018rcs}
\begin{equation}
\label{eq:omega-present-day-implementation}
\Omega_{{\rm GW},0}(k)h^2 = 0.39 \left( \frac{g_*(T_f)}{106.75} \right)^{-1/3} \Omega_{r,0}h^2\, \Omega_{\rm GW}(\eta_f,k).
\end{equation}

\section{Physical formalism for the thermal histories}
\label{sec:sk-finite-transition}

The thermal history affects the SIGW response through both the expansion regime during GW production and the dynamics of transitions between cosmic epochs~\cite{Domenech:2021ztg,Pearce:2023kxp}. We consider two complementary scenarios. The first describes production during an epoch with constant equation-of-state parameter $w$~\cite{Domenech:2019quo}. The second describes a finite eMD--RD transition, in which a pressureless component decays into radiation according to the time-dependent prescription of Ref.~\cite{Pearce:2023kxp}. Within the adopted decay family, the scale and speed of the transition parameterise this history.

\subsection{Production during a constant-$w$ epoch}
\label{sec:sk-constant-w}

We first consider GW production during an epoch with constant equation-of-state parameter $w$, for which the scalar transfer functions and tensor Green function are known analytically.

Epochs with approximately constant $w$ arise naturally when a scalar field dominates the energy density, with $w$ determined by the relative contributions of its kinetic and potential energies. A condensate oscillating coherently in $V\propto|\phi|^n$, with frequency much larger than $H$, has the time-averaged equation of state $\langle w\rangle=(n-2)/(n+2)$~\cite{Turner:1983he}. This interpolates between matter domination ($n=2$), radiation-like behaviour ($n=4$), and a stiff equation of state, $w\to1$, as $n\to\infty$. Alternatively, a canonical scalar with an exponential potential $V\propto e^{-\kappa\phi/M_{\rm Pl}}$ admits a scalar-field-dominated solution with constant $w=\kappa^2/3-1$~\cite{Lucchin:1984yf}\footnote{The scalar-field-dominated solution exists and is an attractor for $\kappa^2<6$ in the absence of other components. In the presence of a background fluid with equation-of-state parameter $w_{\rm b}$, it is an attractor for $\kappa^2<3(1+w_{\rm b})$. For $\kappa^2>3(1+w_{\rm b})$, a scaling solution exists in which the field tracks the background fluid; depending on the initial conditions, it can be preceded by a kinetic-energy-dominated phase with $w\simeq1$~\cite{Copeland:1997et,Ferreira:1997hj}. }. More general scalar-field Lagrangians also admit solutions with independently adjustable constant $w$ and perturbation sound speed~\cite{Balaji:2023ehk}.

These examples motivate the background histories, but do not uniquely specify the scalar perturbations. For the calculation below, we assume an adiabatic perfect fluid with $p=w\rho$ and $c_s^2=w$, and restrict this description to $0<w<1$. In particular, a canonical scalar field can have the same background equation of state while having $c_s^2=1$. An independently varying sound speed is outside the description adopted here~\cite{Domenech:2021ztg,Witkowski:2022mtg}.

For constant $w$, the background evolves as~\cite{Domenech:2019quo}
\begin{equation}
 a(\eta)\propto\eta^{1+b},\qquad \mathcal H=\frac{1+b}{\eta},\qquad b\equiv\frac{1-3w}{1+3w}.
 \label{eq:sk-constant-w-background}
\end{equation}
Radiation domination corresponds to $b=0$, while $b<0$ and $b>0$ describe equations of state stiffer and softer than radiation, respectively. We retain the initial-potential convention of \cref{eq:initial-phi-zeta}, with $w_\ini=w$, so that
\begin{equation}
 C_\ini=\frac{3(1+w)}{5+3w}=\frac{b+2}{2b+3}.
 \label{eq:sk-constant-w-initial-normalisation}
\end{equation}

For a scalar mode with wavenumber $q$, the potential transfer function obeys~\cite{Kohri:2018awv,Domenech:2019quo}
\begin{equation}
 T_\Phi''+3(1+w)\mathcal H T_\Phi'+wq^2T_\Phi=0.
 \label{eq:sk-constant-w-scalar-eom}
\end{equation}
The pressure term produces acoustic oscillations, while expansion damps the potential after sound-horizon entry. For the regular growing mode, taking the initial time sufficiently early that $\sqrt w\,q\eta_\ini\ll1$, the transfer function normalised to its initial value is~\cite{Domenech:2021ztg}
\begin{equation}
 T_\Phi(q,\eta;\eta_\ini) \simeq 2^{b+3/2}\Gamma_{\mathrm E}(b+5/2) \frac{J_{b+3/2}(\sqrt w\,q\eta)} {(\sqrt w\,q\eta)^{b+3/2}}.
 \label{eq:sk-constant-w-scalar-transfer}
\end{equation}
Here $J_\nu$ denotes the Bessel function of the first kind and $\Gamma_{\mathrm E}$ the Euler gamma function. The approximation replaces the finite-time initial normalisation by its early-time limit, in which the transfer function approaches unity.

The background also fixes the effective tensor potential, $a''/a=b(1+b)/\eta^2$. The retarded Green function defined in \cref{eq:greens} is therefore, for $\eta\geq\bar\eta$,
\begin{equation}
 G_k(\eta,\bar\eta) =\frac{\pi}{2}\sqrt{\eta\bar\eta}\, \Big[ J_{b+1/2}(k\bar\eta)Y_{b+1/2}(k\eta) -Y_{b+1/2}(k\bar\eta)J_{b+1/2}(k\eta) \Big],
 \label{eq:sk-constant-w-green}
\end{equation}
and vanishes for $\eta<\bar\eta$. Here $Y_\nu$ denotes the Bessel function of the second kind.

Substituting the scalar transfers for $q=uk$ and $q=vk$ into \cref{eq:source-compact}, together with this propagator in \cref{eq:kernel-definition}, reduces the response to integrals over products of three Bessel functions. At sufficiently late times, with the tensor mode well inside the Hubble horizon and the relevant scalar modes well inside their sound horizons, these integrals admit an analytic expression in terms of the associated Legendre functions~\cite{Domenech:2019quo,Domenech:2021ztg}. In our conventions, the oscillation-averaged kernel takes the form
\begin{equation}
 \overline{I_w^2(u,v,k,\eta)} \simeq \left(\frac{1+b}{k\eta}\right)^{2(1+b)} \mathcal K_w(u,v).
 \label{eq:sk-constant-w-asymptotic}
\end{equation}
This separates the late-time tensor dilution from the time-independent scalar-pair response $\mathcal K_w$.

The response evaluated by the constant-$w$ implementation in \SIGWAY\ is~\cite{Domenech:2021ztg,Witkowski:2022mtg}
\begin{align}
 \mathcal K_w(u,v) &=\frac{2\mathcal C_b}{w^2u^2v^2}\,\mathcal F_b(y), \label{eq:sk-constant-w-kernel}\\
 y&=1-\frac{1-w(u-v)^2}{2wuv}, \label{eq:sk-constant-w-y}\\
 \mathcal C_b &=\frac{4^{2b}\Gamma_{\mathrm E}^4(b+3/2)}{(1+b)^{2(1+b)}} \left(\frac{b+2}{2b+3}\right)^2.
 \label{eq:sk-constant-w-prefactor}
\end{align}
Its remaining scalar-pair dependence is
\begin{equation}
\mathcal F_b(y)=|1-y^2|^b
\begin{cases}
\displaystyle \left[ \mathsf P_b^{-b}(y) +\frac{b+2}{b+1}\mathsf P_{b+2}^{-b}(y) \right]^2 & \\[1ex]
\displaystyle +\frac{4}{\pi^2}\left[ \mathsf Q_b^{-b}(y) +\frac{b+2}{b+1}\mathsf Q_{b+2}^{-b}(y) \right]^2, & -1<y<1,\\[2ex]
\displaystyle \frac{4}{\pi^2}\left[ \mathcal Q_b^{-b}(-y) +\frac{2(b+2)}{b+1}\mathcal Q_{b+2}^{-b}(-y) \right]^2, & y<-1.
\end{cases}
\label{eq:sk-constant-w-legendre}
\end{equation}
Here $\mathsf P_\nu^\mu$ and $\mathsf Q_\nu^\mu$ denote the real Ferrers functions of the first and second kind on $(-1,1)$, respectively, while $\mathcal Q_\nu^\mu$ denotes the Olver-normalised associated Legendre function of the second kind on $(1,\infty)$. Their definitions and normalisation conventions are given in \cref{app:sk-constant-w-special-functions}. The response above already includes the initial potential-to-curvature conversion, so no additional factors of $C_\ini$ are required when convolving it with $\mathcal P_\zeta$.

The two branches cover the scalar-pair integration domain away from their common boundary. Indeed, for $0<w<1$, the triangle inequality $|u-v|\leq1$ implies $y<1$, while
\begin{equation}
 y+1=\frac{w(u+v)^2-1}{2wuv}.
 \label{eq:sk-constant-w-branch-domain}
\end{equation}
Thus $\sqrt w\,(u+v)>1$ selects the Ferrers branch, whereas $\sqrt w\,(u+v)<1$ selects the exterior branch with argument $-y>1$. Their boundary is the acoustic frequency-matching condition
\begin{equation}
 \sqrt w\,(u+v)=1,\qquad y=-1.
 \label{eq:sk-constant-w-resonance}
\end{equation}
At this point, the sum of the two scalar acoustic frequencies equals the tensor frequency. The asymptotic squared response has a logarithm-squared divergence for $w=1/3$ and a power-law divergence for $1/3<w<1$, whereas it remains finite for $0<w<1/3$~\cite{Domenech:2019quo,Domenech:2021ztg}. These formal divergences arise from extending the source-time integrals to infinity. We stress that in a physical set-up the divergence is never encountered, as the integration time is finite and the kernel therefore remains finite.

To connect $\mathcal K_w$ to the GW energy density, we combine \cref{eq:sk-constant-w-asymptotic} with $\mathcal H=(1+b)/\eta$, obtaining
\begin{equation}
 \left(\frac{k}{\mathcal H(\eta)}\right)^2 \overline{I_w^2(u,v,k,\eta)} \simeq \left(\frac{k}{\mathcal H(\eta)}\right)^{-2b} \mathcal K_w(u,v).
 \label{eq:sk-constant-w-energy-response}
\end{equation}
Therefore, although $\mathcal K_w$ is time independent, the GW energy fraction continues to evolve during the constant-$w$ epoch. In the regime of freely propagating subhorizon tensors, this follows directly from $\rho_{\rm GW}\propto a^{-4}$ and $\rho_{\rm tot}\propto a^{-3(1+w)}$, which give $\Omega_{\rm GW}\propto a^{3w-1}$.

For a constant-$w$ epoch followed by an instantaneous transition to radiation domination at $\eta_{\rm rh}$, define the comoving reheating scale
\begin{equation}
 k_{\rm rh}\equiv\mathcal H(\eta_{\rm rh}) =a_{\rm rh}H_{\rm rh} =\frac{1+b}{\eta_{\rm rh}}.
 \label{eq:sk-constant-w-reheating-scale}
\end{equation}
For tensor modes with $k\gg k_{\rm rh}$ whose relevant scalar modes have also entered their sound horizons well before the transition, and assuming negligible additional scalar sourcing during and after it, matching the freely propagating tensors gives
\begin{align}
 \Omega_{\rm GW,rh}(k) &\simeq \frac{1}{6} \left(\frac{k}{k_{\rm rh}}\right)^{-2b} \int_0^\infty \mathrm{d}v \int_{|1-v|}^{1+v}\mathrm{d}u\, \mathcal G(u,v)\mathcal K_w(u,v) \mathcal P_\zeta(uk)\mathcal P_\zeta(vk),
 \label{eq:sk-constant-w-omega-reheating}
\end{align}
where $\Omega_{\rm GW,rh}$ denotes the energy fraction immediately after the transition~\cite{Domenech:2021ztg,Witkowski:2022mtg}. The factor $(k/k_{\rm rh})^{-2b}$ accounts for the evolution of the GW energy fraction before radiation domination and must be retained when $\mathcal K_w$ is used to predict a spectrum from a finite constant-$w$ epoch. The present-day spectrum then follows from \cref{eq:omega-present-day}, using $\Omega_{\rm GW,rh}$ and the radiation degrees of freedom at reheating.

For $w=1/3$, we have $b=0$, so this evolution factor equals unity. \Cref{eq:sk-constant-w-asymptotic} then reduces to
\begin{equation}
 \overline{I_{\rm RD}^2(u,v,k,\eta)} \simeq \frac{\mathcal K_{1/3}(u,v)}{(k\eta)^2},
 \label{eq:sk-constant-w-radiation-limit}
\end{equation}
recovering the standard radiation response~\cite{Kohri:2018awv}.

We next consider a finite eMD--RD transition, for which the expansion history and scalar source must be evolved through the transition.

\subsection{Finite-transition background and decay prescription}
\label{sec:sk-background}

To describe the end of an early matter-dominated era, we adopt the decay model of Ref.~\cite{Pearce:2023kxp}. A pressureless component with density $\rho_m$ decays into radiation with density $\rho_r$ over a finite interval.

We evolve the background and first-order scalar perturbations of the two components. For the second-order tensor source, we adopt the effective single-fluid expression in \cref{eq:source-compact}, using the total background equation of state and the resulting potential transfer. This source prescription omits additional explicit relative-fluid-velocity contributions to reduce numerical complexity. We will comment on the validity below.

The background satisfies
\begin{align}
 \rho_m'&=-(3\mathcal H+a\Gamma)\rho_m, &\rho_r'&=-4\mathcal H\rho_r+a\Gamma\rho_m, \label{eq:sk-background-physical}\\
 a'&=a\mathcal H, &\mathcal H^2&=\frac{a^2}{3M_{\rm Pl}^2}(\rho_m+\rho_r).
 \label{eq:sk-friedmann-physical}
\end{align}
The expansion terms describe the usual dilution of matter and radiation, $\rho_m\propto a^{-3}$ and $\rho_r\propto a^{-4}$ in the absence of decay. Radiation loses energy through both dilution and redshift, giving the additional power of $a^{-1}$. The opposite-sign terms $a\Gamma\rho_m$ transfer the same amount of energy from matter to radiation.

The proper-time decay rate enters these equations as $a\Gamma$, because a conformal-time interval $\mathrm{d}\eta$ corresponds to a proper-time interval $a\,\mathrm{d}\eta$. The decay model specifies the conformal-time profile
\begin{equation}
 \Gamma(\eta)=\frac{\Gamma_{\max}}2 \left[1+\tanh\bigl(\beta(\eta-\eta_\Gamma)\bigr)\right].
 \label{eq:sk-decay-physical}
\end{equation}
For $\beta>0$, the profile midpoint is $\eta_\Gamma$ and its width is set by $\beta^{-1}$. At fixed $\Gamma_{\max}$ and $\eta_\Gamma$, increasing $\beta$ narrows the switch-on of the decay rate; as $\beta\to\infty$, the rate approaches a step function. The constant-rate case is $\beta=0$, for which $\Gamma=\Gamma_{\max}/2$. Conversion becomes efficient when the decay timescale is comparable to or shorter than the expansion timescale, $a\Gamma\gtrsim\mathcal H$. A sharp switch-on produces rapid matter depletion only if $a\Gamma_{\max}\gg\mathcal H$ near $\eta_\Gamma$.

The background quantities entering the scalar source and tensor propagator are
\begin{equation}
 \rho_{\rm tot}=\rho_m+\rho_r,\qquad w(\eta)=\frac{\rho_r}{3\rho_{\rm tot}},\qquad \frac{a''}{a}=\frac{a^2\rho_m}{6M_{\rm Pl}^2} =\frac{\mathcal H^2\rho_m}{2\rho_{\rm tot}}.
 \label{eq:sk-background-derived}
\end{equation}
As matter is converted into radiation, the effective equation of state therefore evolves from $w\simeq0$ in eMD to $w\simeq1/3$ in RD. This change also occurs for a constant decay rate, because the relative densities evolve. The last identity supplies the effective potential in \cref{eq:greens} directly from the background state; it vanishes in pure RD, where the scale factor is linear in conformal time.

\subsection{Scalar perturbations and tensor sourcing}
\label{sec:sk-scalars}
\label{sec:sk-response}

For a scalar mode of magnitude $q$, the density perturbation $\delta_A$ and conformal velocity divergences $\theta_A$, with $A=m,r$, obey the Newtonian-gauge equations of Ref.~\cite{Pearce:2023kxp}:
\begin{align}
 \delta_m'&=-\theta_m+3\Phi'-a\Gamma\Phi -a\Gamma'\frac{\theta_m}{q^2}, \label{eq:sk-dm}\\
 \theta_m'&=-\mathcal H\theta_m+q^2\Phi, \label{eq:sk-vm}\\
 \delta_r'&=-\frac43(\theta_r-3\Phi') +a\Gamma\frac{\rho_m}{\rho_r}(\delta_m-\delta_r+\Phi) +a\Gamma'\frac{\rho_m}{\rho_r}\frac{\theta_m}{q^2}, \label{eq:sk-dr}\\
 \theta_r'&=\frac{q^2}{4}\delta_r+q^2\Phi -a\Gamma\frac{3\rho_m}{4\rho_r} \left(\frac43\theta_r-\theta_m\right), \label{eq:sk-vr}\\
 \Phi'&=-\frac1{3\mathcal H}\left[ q^2\Phi+3\mathcal H^2\Phi +\frac32\mathcal H^2 \frac{\rho_m\delta_m+\rho_r\delta_r}{\rho_{\rm tot}} \right].
 \label{eq:sk-potential}
\end{align}
Mode labels are suppressed. The terms proportional to $\Gamma'$ account for the perturbation of the time-dependent decay prescription under the change to Newtonian gauge and vanish for a constant rate.

For the finite-transition history, the initial time lies deep in eMD, so $w_\ini=0$ and \cref{eq:initial-phi-zeta} fixes $C_\ini=3/5$. With $\Phi_\ini=\Phi_{\mathbf q}(\eta_\ini)$, the adiabatic growing-mode seed is
\begin{equation}
 \delta_{m,\ini}=-2\Phi_\ini,\qquad \delta_{r,\ini}=-\frac83\Phi_\ini,\qquad \theta_{m,\ini}=\theta_{r,\ini}=\frac{q^2\eta_\ini}{3}\Phi_\ini.
 \label{eq:sk-scalar-ic}
\end{equation}
Because the system is linear, dividing the potential solution by $\Phi_\ini$ gives precisely $T_\Phi(q,\eta;\eta_\ini)$ of \cref{eq:potential-transfer}.

In the effective single-fluid source adopted above, we evaluate \cref{eq:source-compact} with this transfer function and the evolving background $w(\eta)$. The initial normalisation remains $C_\ini=3/5$ throughout the transition, as fixed by the initial eMD growing mode. Inserting this source and the evolved background into \cref{eq:kernel-definition,eq:spectra} gives the finite-transition response and spectrum within the stated source prescription.

Ref.~\cite{Kumar:2024hsi} showed that, when matter decays into radiation, the second-order source contains, besides the potential term of \cref{eq:source-compact}, an additional contribution quadratic in the matter--radiation relative velocity, $v_{\rm rel}\equiv-(\theta_m-\theta_r)/q^2$, weighted by $w(1-3w)/(1+w)$ (their Eqs.~5.10--5.12). For simplicity, we do not include it here since its impact may be limited in two ways. First, the weight vanishes both in eMD ($w=0$) and in RD ($w=1/3$), so the term acts only while matter and radiation are both abundant, i.e.\ during the transition itself. Second, $v_{\rm rel}\to0$ for superhorizon modes, so only scalar modes that are already inside the horizon at the transition, $q\,\eta_R\gtrsim1$ with $\eta_R$ the reference transition scale defined in \cref{sec:sk-spectrum}, are affected. Modes entering the horizon after the transition ($q\,\eta_R\lesssim1$) and the RD tail are unaffected, while the modes that entered the horizon during the eMD era, $q\,\eta_R\gtrsim1$, which carry the resonant enhancement, are where Ref.~\cite{Kumar:2024hsi} finds $\Omega_{\rm GW}$ to be increased with respect to the potential-only result.

The duration over which this additional source operates is determined by the evolving matter--radiation composition. For $\beta>0$, the prescribed decay rate has a 10--90\% rise width $\Delta\eta_\Gamma=\ln(9)/\beta$, whereas the duration of matter depletion follows from the coupled background evolution. These timescales do not need to coincide. The finite-transition spectra computed here therefore correspond to the potential-only source prescription stated above. Assessing the quantitative accuracy of this approximation, including its dependence on the speed of the transition, requires comparison with the full two-fluid tensor source.

\subsection{Reference transition scale and physical units}
\label{sec:sk-spectrum}

The matched eMD--RD scale-factor fit defines the reference scale $\eta_R$ used for calibration and physical units. A fit to two late-RD points defines $\eta_{\mathrm{RD}}$ and sets the conformal-time origin of the analytical RD solution. Both fits are specified in \cref{sec:sk-calibration}.

The physical scale is assigned through the temperature parameter $T_R$, using the relation adopted by Ref.~\cite{Pearce:2023kxp}:
\begin{equation}
 \eta_R(T_R)=1.164\times10^{-7}\,\mathrm{Mpc} \left(\frac{T_R}{\mathrm{GeV}}\right)^{-1} \left(\frac{g_{*s,R}}{106.75}\right)^{1/3} \left(\frac{g_{*,R}}{106.75}\right)^{-1/2}.
 \label{eq:sk-temperature-map}
\end{equation}
This is the RD conformal-time--temperature relation evaluated at the fitted reference scale. It assigns units to the calibrated solution; it does not identify $T_R$ with the instantaneous radiation temperature at density equality for every transition profile.

With $a_0=1$, a physical comoving wavenumber $k$ corresponds to
\begin{equation}
 f_0=\frac{ck}{2\pi},
 \label{eq:sk-frequency-map}
\end{equation}
with the distance units converted consistently. The source-era and present-day energy densities follow \cref{eq:omega-source-era,eq:omega-present-day-implementation}.

\section{Numerical  implementation}
\label{sec:sk-numerics}

In this section we describe how the induced GW spectrum is computed for the two thermal histories of \cref{sec:sk-finite-transition}, both of which we implement in \SIGWAY~\cite{LISACosmologyWorkingGroup:2025vdz}.

For a constant-$w$ epoch, we implement the analytical kernel of \cref{sec:sk-constant-w} in \SIGWAY. Its evaluation requires associated Legendre functions whose degree and order vary continuously with $w$. We implement these functions natively in \texttt{JAX} through the Gauss hypergeometric series. For inference, we instead use a Chebyshev approximation of $\mathcal F_b(y)$, constructed from the direct calculation. We discuss its accuracy and computational cost in \cref{app:sfm-special-functions}.

For a finite eMD--RD transition, no closed-form expression for the kernel is known in general, and it has to be computed numerically, as in Ref.~\cite{Pearce:2023kxp}. For inference, however, the full spectrum must be recomputed at every point in parameter space, and solving the scalar and tensor equations for every pair of modes entering the momentum integral would be too expensive for this purpose. We therefore develop \texttt{SIGWKernels}, a \texttt{C++} code designed to make this repeated evaluation feasible.

We solve the background, the scalar perturbations of matter and radiation and the tensor Green function through the transition, evolving the background together with each set of equations. Each scalar mode is followed until the matter contribution to the potential becomes negligible, after which it is matched to its solution in radiation domination. Similarly, the Green function is matched to free propagation in radiation domination once $a''/a\ll k^2$.

The kernel of a pair $(uk,vk)$ combines the transfer functions of the two scalar modes with the Green function of the tensor mode. The Green function depends only on $k$, so a single solution serves all pairs contributing to a given tensor mode. We obtain it at all source times from two homogeneous solutions, in a single integration. The transfer functions depend only on their own scalar wavenumber and vary smoothly with it, so instead of solving every scalar mode entering the integral, we solve a grid of wavenumbers covering the required range, refined until interpolation between neighbouring modes reproduces direct solutions within a given tolerance. Since neighbouring modes oscillate at slightly different frequencies, their phases differ at a given time. We therefore express the state $(T_\Phi,\sqrt3\,T_\Phi'/q)$ of each mode through an amplitude and a phase, and interpolate these rather than $T_\Phi$ itself. Once all three modes have been matched, the remaining source-time integral is done analytically~\cite{Kohri:2018awv,Pearce:2023kxp}, which avoids integrating numerically over many late-time oscillations.

\subsection{Background evolution and calibration}
\label{sec:sk-dimensionless}
\label{sec:sk-unit-interface}
\label{sec:sk-calibration}

\texttt{SIGWKernels} measures conformal times in units of $\eta_R$ and wavenumbers in units of $\eta_R^{-1}$. We denote these dimensionless quantities with a tilde,
\begin{equation}
 \widetilde\eta=\frac{\eta}{\eta_R}, \qquad \widetilde k=k\eta_R, \qquad \widetilde q=q\eta_R, \qquad \widetilde\beta=\beta\eta_R.
 \label{eq:sk-rescaling-a}
\end{equation}
The parameter $\widetilde\beta$ controls the speed of the transition, while $T_R$ sets its physical scale through $\eta_R(T_R)$ in \cref{eq:sk-temperature-map}. For a constant scale-factor normalisation $a_\star$, the background quantities are rescaled as
\begin{equation}
 \widetilde a=\frac{a}{a_\star}, \qquad \widetilde\rho_A= \frac{a_\star^2\eta_R^2}{M_{\rm Pl}^2}\rho_A, \qquad \widetilde\Gamma=a_\star\eta_R\Gamma, \qquad \widetilde{\mathcal H}=\eta_R\mathcal H,
 \label{eq:sk-calibration-units}
\end{equation}
where $A\in\{m,r\}$ and $M_{\rm Pl}$ is the reduced Planck mass. The normalisation $a_\star$ enters the rate because the decay appears as $a\Gamma$ in the conformal-time background equations. In the rest of this section, quantities without a tilde are physical, and primes denote $\mathrm{d}/\mathrm{d}\eta$.

The background is initialised deep in eMD, where $a\propto\eta^2$ and $\mathcal H=2/\eta$, with
\begin{equation}
 \rho_{m,\ini}=\frac{12M_{\rm Pl}^2}{a_\ini^2\eta_\ini^2}, \qquad \frac{\rho_{r,\ini}}{\rho_{m,\ini}}=\left(\frac{\eta_\ini}{\eta_R}\right)^2,
 \label{eq:sk-background-ic}
\end{equation}
and evolved through the transition with \cref{eq:sk-background-physical,eq:sk-friedmann-physical}. For numerical stability, we write the decay rate of \cref{eq:sk-decay-physical} in the equivalent sigmoid form
\begin{equation}
 \Gamma(\eta)=\frac{\Gamma_{\max}}{1+e^{-2\beta(\eta-\eta_\Gamma)}},
 \label{eq:sk-decay-sigmoid}
\end{equation}
which keeps the small early-time rate that would be lost when $\tanh[\beta(\eta-\eta_\Gamma)]$ rounds to $-1$. This background solution defines the characteristic times introduced below and the matching criteria of \cref{sec:sk-scalar-match}. The perturbation and Green-function equations are integrated together with their own copy of the background equations.

As in Ref.~\cite{Pearce:2023kxp}, the reference transition scale $\eta_R$ is defined by the fit
\begin{equation}
 a_{\rm fit}(\eta)=a_R^{\rm fit}
 \begin{cases}
  (\eta/\eta_R)^2, & \eta<\eta_R,\\
  2\eta/\eta_R-1, & \eta\geq\eta_R,
 \end{cases}
 \label{eq:sk-transition-fit}
\end{equation}
which is continuous with continuous first derivative at $\eta_R$. Its two parameters are fixed by anchoring it at one point deep in eMD and one late in RD. A second fit, of the linear form $a\propto 2\eta/\eta_{\rm RD}-1$ to two points late in RD, gives
\begin{equation}
 \mathcal H_{\rm RD}(\eta)=\frac{1}{\eta-\eta_{\rm RD}/2},
 \label{eq:sk-rd-fit}
\end{equation}
and fixes the time origin $\eta_{\rm RD}/2$ of the analytical solutions in radiation domination. Neither $\eta_R$ nor $\eta_{\rm RD}$ needs to coincide with matter--radiation equality. The two differ for gradual transitions and approach one another as the transition becomes sharper (\cref{app:sk-background-calibration}).

The decay parameters are calibrated so that the fit of \cref{eq:sk-transition-fit} gives $\widetilde\eta_R=1$ for every $\widetilde\beta$, which makes $\eta_R$ the unit of time. The reference rate $\Gamma_R$ is the constant rate ($\widetilde\beta=0$, for which $\Gamma=\Gamma_{\max}/2$) that gives $\widetilde\eta_R=1$. For $\widetilde\beta>0$, we fix $\Gamma_{\max}/\Gamma_R$ so that $a\Gamma_{\max}\gg\mathcal H$ near $\eta_\Gamma$, and adjust $\eta_\Gamma$ until $\widetilde\eta_R=1$ is recovered.

With this calibration, the dimensionless background, perturbations and kernel are specified by $\widetilde\beta$. The reheating temperature sets the physical scale through $\eta_R(T_R)$: a dimensionless wavenumber $\widetilde k$ corresponds to the physical wavenumber $k=\widetilde k/\eta_R(T_R)$, with $\eta_R(T_R)$ given by \cref{eq:sk-temperature-map}, and to the present-day frequency $f_0=ck/2\pi$ of \cref{eq:sk-frequency-map}, while the decay rate converts as in \cref{app:sk-background-calibration}. At a fixed observed frequency, changing $T_R$ changes $k\eta_R$, and with it the time at which the corresponding modes enter the horizon relative to the transition. When the primordial spectrum is also given in units of $\eta_R^{-1}$ and $g_*$ is held fixed, changing $T_R$ simply shifts $\Omega_{\rm GW}$ in frequency.

\subsection{Perturbation evolution and matching}
\label{sec:sk-scalar-match}
\label{sec:sk-green}

Let us now follow a single scalar mode of wavenumber $q$ through the transition. Its evolution is given by \crefrange{eq:sk-dm}{eq:sk-potential}. We integrate these together with the background equations \cref{eq:sk-background-physical,eq:sk-friedmann-physical}, so that every coefficient is read off the same solution. Each mode is initialised deep in eMD, while it is still outside the horizon, using the background and adiabatic initial conditions of \cref{eq:sk-background-ic,eq:sk-scalar-ic}.\footnote{Each mode is integrated with an adaptive Dormand--Prince scheme at relative tolerance $10^{-9}$, and stored as a cubic Hermite spline of $T_\Phi$ and its ODE-derived derivative.}

In RD, the potential is given analytically by
\begin{equation}
 T_\Phi^{\rm RD}(q,\eta) =\frac{3\sqrt3}{q(\eta-\eta_{\rm RD}/2)} \left[ A_q\, j_1\!\left(\frac{q(\eta-\eta_{\rm RD}/2)}{\sqrt3}\right) +B_q\, y_1\!\left(\frac{q(\eta-\eta_{\rm RD}/2)}{\sqrt3}\right) \right],
 \label{eq:sk-rd-scalar}
\end{equation}
where $j_1$ and $y_1$ are spherical Bessel functions and $\eta_{\rm RD}/2$ is the shift fixed by the late-RD fit of \cref{eq:sk-rd-fit}. Following Ref.~\cite{Pearce:2023kxp}, we match onto this solution once the matter term in the total density perturbation $\rho_m\delta_m+\rho_r\delta_r$ of \cref{eq:sk-potential} has become negligible. The matching time $\eta_{\rm osc}(q)$ is the time when
\begin{equation}
 \frac{\rho_m|\delta_m|}{\rho_r|\delta_r|}=10^{-4}
 \label{eq:sk-scalar-event}
\end{equation}
is first crossed from above, located by bisection on the solver's dense output; it therefore depends on both $q$ and $\widetilde\beta$. The coefficients $A_q$ and $B_q$ follow from continuity of $T_\Phi$ and $T_\Phi'$ at $\eta_{\rm osc}$.

The threshold balances two requirements. The neglected matter term must be small, because an error in the amplitude of $T_\Phi$ carries directly into the kernel. Matching later, however, means integrating the oscillating solution numerically for longer. In our implementation, tightening the threshold to $10^{-6}$ changes the late-time potential and its derivative by order $10^{-5}$ of their oscillation amplitudes, at the cost of a few per cent more ODE evaluations.

A tensor mode $k$ requires the transfer functions at every pair $(uk,vk)$ entering the momentum integral. Since $T_\Phi$ depends smoothly on $q$, we solve a discrete set of wavenumbers spanning the required range and interpolate between them. The initial set combines logarithmic spacing with a linear spacing of at most $\Delta\widetilde q=1$, and is refined by bisection. We solve the mode midway between two neighbours, compare its $T_\Phi$ and $T_\Phi'/q$ with the values interpolated from the two neighbours, and split the interval if they disagree; midpoints that agree are kept as additional nodes. The comparison is made at two sets of times: across the numerical evolution up to the latest matching time of the three modes compared, with additional samples around $\eta_R$, and over one oscillation period in the radiation era. The radiation-era agreement, which determines the analytical tail of \cref{sec:sk-tail}, is required to be stricter.

Two neighbouring modes oscillate at slightly different frequencies, so their phases drift apart in time. A direct average of $T_\Phi$ would therefore damp the oscillation amplitude and bias the coherent source integral of \cref{sec:sk-tail}. We avoid this in two ways. First, when interpolating to a wavenumber $q$, we continue each neighbour after its own $\eta_{\rm osc}$ with the RD solution for $q$, fixed by continuity with that neighbour's $T_\Phi$ and $T_\Phi'$ at $\eta_{\rm osc}$. Once both neighbours are matched, they oscillate at the frequency of mode $q$, so their phase difference no longer grows.

Second, we write the state $(T_\Phi,\sqrt3\,T_\Phi'/q)$ of each neighbour as an amplitude and a phase and interpolate these separately, rather than $T_\Phi$ itself. When the two neighbours are in phase, this reduces to ordinary linear interpolation. The RD coefficients of the interpolated mode follow from continuity at $\max\{\eta_{\rm osc}(q_-),\eta_{\rm osc}(q_+),20/q\}$, once both neighbours $q_\pm$ have been matched and the mode is well inside the horizon.

Let us now turn to the tensor modes. The retarded propagator $G_k(\eta,\bar\eta)$ of \cref{eq:greens} feels the expansion only through the term $a''/a$, which is set by the matter density, \cref{eq:sk-background-derived}, and vanishes in pure RD, where $a$ is linear in conformal time. In other words, once $a''/a\ll k^2$ the tensor mode is effectively a free wave, and its subsequent evolution is known analytically. Following Ref.~\cite{Pearce:2023kxp}, we take this to happen at the time $\eta_G(k)$ at which $a''/a$ falls below this threshold for the last time,
\begin{equation}
 \left.\frac{a''}{a}\right|_{\eta=\eta_G(k)} = 10^{-12} k^2.
 \label{eq:sk-green-event}
\end{equation}

Since the propagator depends only on $k$, it is convenient to construct it once for all source times. Let $\chi_1$ and $\chi_2$ be two independent solutions of the homogeneous equation,
\begin{equation}
 \chi_j''+\left(k^2-\frac{a''}{a}\right)\chi_j=0, \qquad j=1,2,
 \label{eq:sk-fundamental-basis}
\end{equation}
which we evolve backwards from $\eta_G$ through the transition, together with the background. The retarded Green function is then given, for $\eta>\bar\eta$, by
\begin{equation}
 G_k(\eta,\bar\eta)= \frac{\chi_1(\bar\eta)\chi_2(\eta)-\chi_2(\bar\eta)\chi_1(\eta)}{W}, \qquad W=\chi_1\chi_2'-\chi_2\chi_1'.
 \label{eq:sk-green-from-basis}
\end{equation}
Note that, since \cref{eq:sk-fundamental-basis} has no friction term, the Wronskian is constant, and one can check that $G_k$ vanishes at $\eta=\bar\eta$ while its derivative jumps by one, as required by \cref{eq:greens}. Thus, a single backward evolution gives the propagator at every source time, and the same propagator serves every scalar pair that contributes to the tensor mode $k$.

After $\eta_G$ the tensor mode oscillates freely, and we may write
\begin{equation}
 G_k(\eta,\bar\eta)=E_k(\bar\eta)\cos(k\eta) +F_k(\bar\eta)\sin(k\eta), \qquad \eta\geq\eta_G,
 \label{eq:sk-green-projection}
\end{equation}
where $E_k$ and $F_k$ follow from continuity of $G_k$ and $\partial_\eta G_k$ at $\eta_G$. For a source acting before $\eta_G$, these coefficients carry the effect of $a''/a$ between $\bar\eta$ and $\eta_G$. For a source acting after $\eta_G$, they reduce to those of the free retarded solution,
\begin{equation}
 G_k^{\rm RD}(\eta,\bar\eta)=\frac{\sin[k(\eta-\bar\eta)]}{k},\qquad E_k=-\frac{\sin(k\bar\eta)}k,\qquad F_k=\frac{\cos(k\bar\eta)}k.
 \label{eq:sk-green-rd}
\end{equation}
Note that, as $a''/a$ vanishes in RD, the tensor phase requires no shift of the time origin, in contrast to the scalar solution of \cref{eq:sk-rd-scalar}.

\begin{figure}[!t]
    \centering
    \includegraphics[width=\linewidth]{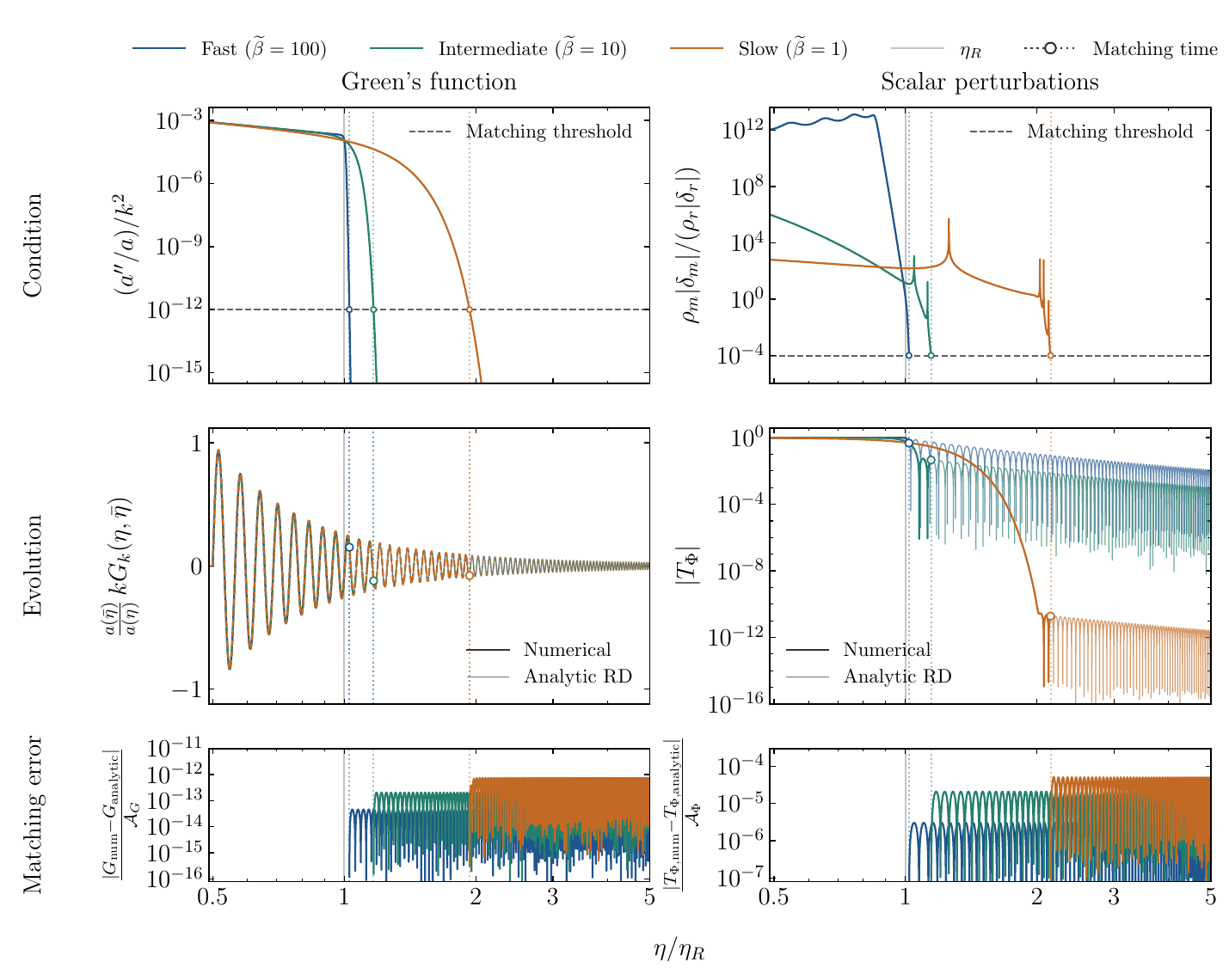}
    \caption{Matching to radiation domination for three calibrated transitions, $\widetilde\beta=1$, $10$ and $100$, for a tensor mode $\widetilde k=100$ and a scalar mode $\widetilde q=100$. The left column shows the Green function at fixed source time $\bar\eta=0.5\,\eta_R$, and the right column the scalar transfer function; the vertical grey line marks $\eta_R$. \textbf{Top:} matching conditions $(a''/a)/k^2$ and $\rho_m|\delta_m|/(\rho_r|\delta_r|)$, with the thresholds of \cref{eq:sk-green-event,eq:sk-scalar-event} as dashed lines and the matching times as open circles. \textbf{Middle:} the weighted propagator $[a(\bar\eta)/a(\eta)]\,kG_k(\eta,\bar\eta)$ and $|T_\Phi|$, from the numerical evolution (thick) and the matched RD solutions (thin). \textbf{Bottom:} difference between the continued numerical evolution and the RD solution matched at the same state, normalised by the amplitudes $\mathcal A_G$ and $\mathcal A_\Phi$ of \cref{eq:sk-matching-amplitudes}.}
    \label{fig:sk-matching-validation}
\end{figure}

We show in \cref{fig:sk-matching-validation} the numerical evolution together with the matched RD continuations for three calibrated transition histories. The tensor and scalar criteria, \cref{eq:sk-green-event,eq:sk-scalar-event}, select their matching times independently, so that the two switches may occur in either order: for $\widetilde\beta=100$ the scalar mode is matched first, whereas for $\widetilde\beta=1$ the Green function is. For the slow transition, the potential decays by more than ten orders of magnitude before matching. This is the decay of the source that underlies the suppression of the signal for gradual transitions~\cite{Inomata:2019zqy}.

To quantify the accuracy of the matching, we compare the continued numerical evolution with the RD solutions, normalising the differences by the amplitude of the free tensor oscillation and by the envelope of the scalar oscillation,
\begin{equation}
 \mathcal A_G=\left(E_k^2+F_k^2\right)^{1/2}, \qquad \mathcal A_\Phi=\left(A_q^2+B_q^2\right)^{1/2} \left(J_q^2+Y_q^2\right)^{1/2},
 \label{eq:sk-matching-amplitudes}
\end{equation}
where $J_q$ and $Y_q$ denote the two independent solutions multiplying $A_q$ and $B_q$ in \cref{eq:sk-rd-scalar}, i.e.\ $3\sqrt3\,j_1(x_q)/x_q$ and $3\sqrt3\,y_1(x_q)/x_q$, with $x_q=q(\eta-\eta_{\rm RD}/2)/\sqrt3$. The normalised differences remain below $8\times10^{-13}$ for the propagator and $6\times10^{-5}$ for the scalar transfer.

\subsection{Kernel assembly}
\label{sec:sk-tail}

Let us now assemble the kernel. At a late time $\eta_f$, the propagator of \cref{eq:sk-green-projection} gives
\begin{equation}
 I=I_c\cos(k\eta_f)+I_s\sin(k\eta_f),\qquad \overline{I^2}=\frac12\left(I_c^2+I_s^2\right).
 \label{eq:sk-response-vector}
\end{equation}

\begin{figure}[!t]
    \centering
    \includegraphics[width=\linewidth]{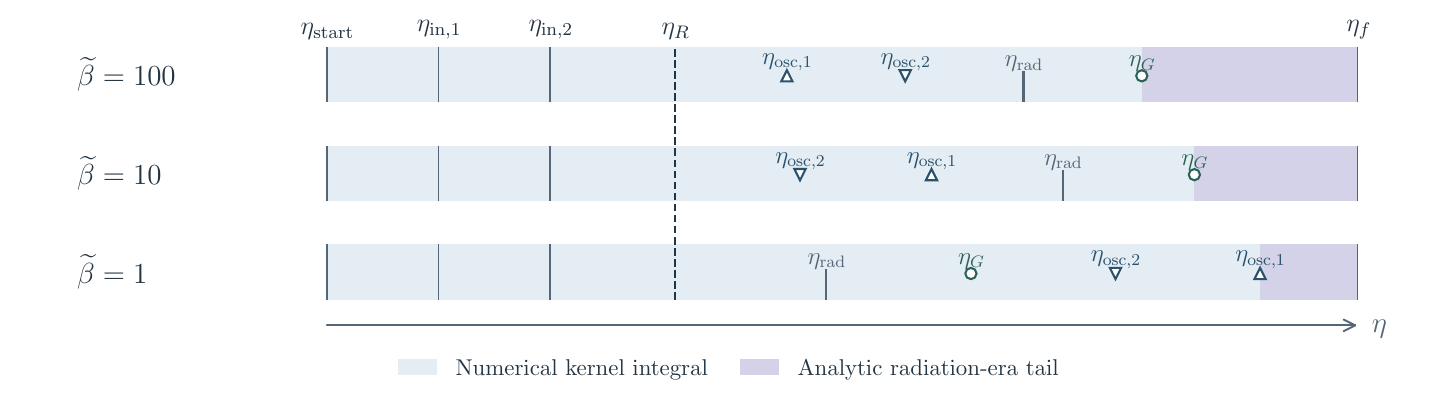}
    \caption{Schematic of the source-time integration for the tensor mode $\widetilde k=100$ and the scalar pair $(u\widetilde k,v\widetilde k)=(65,50)$, for fast ($\widetilde\beta=100$), intermediate ($\widetilde\beta=10$) and slow ($\widetilde\beta=1$) transitions. The kernel integral starts at $\eta_{\rm start}$, and $\eta_{{\rm in},j}$ marks the initial time $\eta_\ini$ of scalar mode $j$. Triangles mark the scalar matching times $\eta_{{\rm osc},j}$, circles the Green-function matching time $\eta_G(k)$, and the dashed line $\eta_R$. The line labelled $\eta_{\rm rad}$ marks the time after which matter is negligible in the background. The shading changes at the split $\eta_*$ between the numerical integral and the analytical RD tail, and $\eta_f$ is the late evaluation time. Horizontal separations are schematic.}
    \label{fig:sk-eta-schematic}
\end{figure}

It is convenient to split the source-time integral at the time after which every factor of the integrand is known analytically. For a tensor mode $k$, we take
\begin{equation}
 \eta_*(k)=\max\Big\{\eta_G(k),\ \max_{q\in\mathcal Q_k}\eta_{\rm osc}(q)\Big\},
 \label{eq:sk-eta-star}
\end{equation}
where $\mathcal Q_k$ is the set of tabulated scalar modes entering the pairs that contribute to $k$, including both neighbours whenever a transfer is interpolated. Note that the background requires no separate condition. Since $a''/a$ is proportional to $\rho_m$, \cref{eq:sk-background-derived}, at $\eta_G$ we have
\begin{equation}
 \frac{\rho_m}{\rho_{\rm tot}} =2\times10^{-12}\left(\frac{k}{\mathcal H}\right)^2.
 \label{eq:sk-matter-fraction-etaG}
\end{equation}
The scalar modes, however, can still be driven by matter after this time. The matter density perturbation $\delta_m$ of subhorizon modes grows during eMD, so the matter term in \cref{eq:sk-potential} need not be negligible even once $\rho_m$ is negligible in the background. This is especially the case for slow transitions, in which the matter component decays gradually. \Cref{fig:sk-eta-schematic} shows an example for a fast ($\widetilde\beta=100$), an intermediate ($\widetilde\beta=10$) and a slow ($\widetilde\beta=1$) transition. For the fast and intermediate transitions, both scalar modes are matched before the Green function, so that $\eta_*=\eta_G$. For the slow transition, instead, the scalar modes are matched after the background has become radiation dominated and the Green function has been matched, and $\eta_*=\eta_{{\rm osc},1}$.

Since every factor is already analytic after the matching times of each pair, taking a common $\eta_*$ for all pairs at fixed $k$ leaves the result unchanged. It allows all pairs to be integrated on the same discrete set of source times: the Green coefficients and the background are computed once per $k$, and each tabulated scalar mode is sampled once and reused by every pair it enters. 

To resolve the oscillations of both the Green function and
the scalar transfer functions, we divide
$[\eta_{\rm start},\eta_*]$ into equal intervals of width
\begin{equation}
 \Delta\eta\leq
 \frac{2\pi\sqrt3}
 {\max\{\sqrt3\,k,\ q_{\max}(k)\}},
 \label{eq:sk-quad-panel}
\end{equation}
where $q_{\max}(k)$ is the largest scalar wavenumber among
the pairs contributing to $k$. Each interval thus spans at
most one tensor oscillation period $2\pi/k$ or one acoustic
period $2\pi\sqrt3/q_{\max}(k)$, whichever is shorter.
We integrate the amplitudes numerically on each interval
using Gauss--Legendre quadrature~\cite{Bogaert:2014},
\begin{equation}
 \begin{pmatrix} I_c^{\rm num}\\ I_s^{\rm num}\end{pmatrix}
 =\frac{k^2}{a_f}\int_{\eta_{\rm start}}^{\eta_*}\mathrm{d}\bar\eta\, a(\bar\eta)\,f_{\mathrm{src}}(u,v,k,\bar\eta)
 \begin{pmatrix} E_k(\bar\eta)\\ F_k(\bar\eta)\end{pmatrix},
 \qquad a_f=a_{\rm RD}(\eta_f),
 \label{eq:sk-numerical-response}
\end{equation}
where the lower limit $\eta_{\rm start}$ lies deep in eMD. Before its initial time $\eta_\ini(q)$, each scalar mode is frozen outside the horizon with $T_\Phi=1$, and after its matching time it follows its RD solution.

After $\eta_*$, both scalar transfers are given by \cref{eq:sk-rd-scalar} and the propagator by \cref{eq:sk-green-rd}, so the remaining integral can be done analytically with the closed-form primitive of Kohri and Terada~\cite{Kohri:2018awv}, after rescaling the matched coefficients by $9/10=(3/5)/(2/3)$, since Ref.~\cite{Kohri:2018awv} normalises the transfer function to unity during RD rather than eMD~\cite{Pearce:2023kxp}. This avoids integrating numerically over the many late-time oscillations. Written in the same conformal time as the numerical integral, the tail reads
\begin{equation}
 \begin{pmatrix} I_c^{\rm tail}\\ I_s^{\rm tail}\end{pmatrix}
 =\frac{k}{\eta_f-\eta_{\rm RD}/2} \int_{\eta_*}^{\eta_f}\mathrm{d}\bar\eta\, (\bar\eta-\eta_{\rm RD}/2)\,f_{\mathrm{src}}^{\rm RD}(u,v,k,\bar\eta)
 \begin{pmatrix}-\sin(k\bar\eta)\\ \cos(k\bar\eta)\end{pmatrix},
 \label{eq:sk-tail-response}
\end{equation}
where $f_{\mathrm{src}}^{\rm RD}$ is the source of \cref{eq:source-compact} with $w=1/3$. The scalar solutions carry the shifted time origin of \cref{eq:sk-rd-fit}, while the tensor phase keeps the original one, as in the numerical integral, so that the two contributions add coherently.

Away from the resonance $u+v=\sqrt3$, the tail reaches its late-time limit well before $\eta_f$, and we take $\eta_f\to\infty$ in the primitive, so that the kernel no longer depends on $\eta_f$. Near the resonance, the source oscillates at the frequency of the tensor mode, so its contributions keep adding up, and at $\eta_f$ the kernel is still growing logarithmically. This is the finite-time form of its divergence at $u+v=\sqrt3$, and there we evaluate the primitive at $\eta_f$ itself. The band in which this applies narrows as $\eta_f$ grows. Since the divergence is integrable, the spectrum converges
provided the momentum quadrature resolves the resonant band.

Finally, we add both contributions before squaring,
\begin{equation}
 \overline{I^2(u,v,k,\eta_f)}=\frac12\left[ \left(I_c^{\rm num}+I_c^{\rm tail}\right)^2+ \left(I_s^{\rm num}+I_s^{\rm tail}\right)^2\right].
 \label{eq:sk-kernel-assembly}
\end{equation}

\subsection{The induced GW spectrum}
\label{sec:sk-common-framework}
\label{sec:sk-quadrature}
\label{sec:sk-output}

We write the integral over the scalar momenta in terms of the variables
\begin{equation}
 t=u+v-1,\qquad s=u-v,\qquad u=\frac{1+t+s}{2},\qquad v=\frac{1+t-s}{2},\qquad \mathrm{d}u\,\mathrm{d}v=\frac12\mathrm{d}t\,\mathrm{d}s.
 \label{eq:sk-st-coordinates}
\end{equation}
The domain $|1-v|\leq u\leq 1+v$ becomes $t\geq0$, $-1\leq s\leq1$. Since exchanging the two scalar modes sends $s\to-s$ and leaves the integrand unchanged, we integrate only over $0\leq s\leq1$. In these variables the geometric factor of \cref{eq:geometric-factor} reads
\begin{equation}
 \mathcal G(s,t)= \left[\frac{t(t+2)(1-s^2)}{(1+t)^2-s^2}\right]^2 .
 \label{eq:sk-st-geometry}
\end{equation}
Rewriting \cref{eq:spectra} in these variables and using \cref{eq:omega-source-era}, the spectrum at a time $\eta_f$ reads
\begin{align}
 \Omega_{\rm GW}(\eta_f,k)=\frac16 \left(\frac{k}{\mathcal H(\eta_f)}\right)^2 \int_0^\infty \mathrm{d}t\int_0^1\mathrm{d}s\, & \mathcal G(s,t)\,\overline{I^2(s,t,k,\eta_f)} \nonumber\\
 &\times \mathcal P_\zeta\!\left(k\,\frac{t+s+1}{2}\right) \mathcal P_\zeta\!\left(k\,\frac{t-s+1}{2}\right).
 \label{eq:sk-common-spectrum}
\end{align}

When the primordial spectrum has a sharp cutoff, $\mathcal P_\zeta(q)=0$ for $q>k_{\max}$, as for all the sources we consider for the finite transition, the scalar-pair integral of \cref{eq:sk-common-spectrum} is restricted to
\begin{equation}
 0\leq t\leq t_{\max},\qquad 0\leq s\leq\min(1,\,t_{\max}-t),\qquad t_{\max}=\frac{2k_{\max}}{k}-1.
 \label{eq:sk-support-domain}
\end{equation}
This is because two scalar modes can only source a tensor mode up to their summed wavenumber, so that tensor modes with $k\geq2k_{\max}$ are not sourced at all. It is convenient to take $t$ as the outer integration variable, since the resonance $u+v=\sqrt3$ then lies at $t_{\rm res}=\sqrt3-1$ independently of $s$. To resolve the kernel in the vicinity of the resonance, we cluster the quadrature nodes on either side of $t_{\rm res}$ through the change of variables
\begin{equation}
 t=t_{\rm res}\mp\ell\,x^4,\qquad 0\leq x\leq1,
 \label{eq:sk-quad-cluster}
\end{equation}
where $\ell$ is the length of the corresponding integration
interval. The Jacobian $|\mathrm{d}t/\mathrm{d}x|=4\ell x^3$
suppresses the logarithmic divergence at the resonance.
We use Gauss--Legendre quadrature over the domain of
\cref{eq:sk-support-domain}, splitting the integration
interval at $t=t_{\max}-1$ whenever it lies within the
domain, to account for the change in the upper integration
limit in $s$.

To compute $\Omega_{\rm GW}$ at a given point in parameter space, we evaluate the kernels of all contributing tensor modes and scalar pairs at a common time $\eta_f$, deep in RD and after every matching time. Once the tensor modes propagate freely, their amplitude decays as $1/a$, while in RD the conformal Hubble rate also decays as $1/a$, so that
\begin{equation}
 \overline{I^2}\propto a_f^{-2},\qquad \left(\frac{k}{\mathcal H(\eta_f)}\right)^2\propto a_f^{2}.
 \label{eq:sk-late-scaling}
\end{equation}
The combination entering \cref{eq:sk-common-spectrum} therefore does not depend on $\eta_f$, except in the resonant band of \cref{sec:sk-tail}, and we evaluate $\mathcal H(\eta_f)$ from the late-RD fit of \cref{eq:sk-rd-fit}. The present-day spectrum then follows from \cref{eq:omega-present-day-implementation}, with $g_*=g_{*s}=106.75$ and $\Omega_{r,0}h^2=4.16\times10^{-5}$.

For a constant-$w$ epoch, we instead evaluate \cref{eq:sk-common-spectrum} at reheating, where $(k/\mathcal H)^2\,\overline{I_w^2}$ reduces to $(k/k_{\rm rh})^{-2b}\mathcal K_w$ (\cref{sec:sk-constant-w}), and the present-day spectrum follows from \cref{eq:omega-present-day-implementation} with the same $\Omega_{r,0}h^2=4.16\times10^{-5}$. In this case, we use composite Simpson quadrature with uniformly spaced nodes in $s$ and $x$, where $x$ is defined by \cref{eq:sk-quad-cluster} with $t_{\rm res}=1/\sqrt{w}-1$. The quadrature nodes in $t$ thus follow the position of the resonance as $w$ varies. The two clustered segments end at $|t-t_{\rm res}|=t_{\rm c}$, with $t_{\rm c}\simeq10^{-4}/(4\sqrt w)$, and the contribution of the interval $|t-t_{\rm res}|<t_{\rm c}$ is added analytically (see \cref{app:sfm-special-functions}).

\section{Mock LISA data and \GWB{} inference}
\label{sec:LISA_inference}
 
In this section, we describe the procedure we follow to generate mock LISA data and perform inference on the \GWB{} signal. As already mentioned in the introduction, in this work, we use the \texttt{SGWBinner} pipeline introduced in Refs.~\cite{Caprini:2019pxz,Flauger:2020qyi}. Since the code has already been used to forecast the ability of the LISA mission to measure SIGWs~\cite{LISACosmologyWorkingGroup:2025vdz}, in this work we closely follow the same procedure. Therefore, we limit the discussion to the main ingredients of the analysis and refer to the literature for details. The main difference with respect to Ref.~\cite{LISACosmologyWorkingGroup:2025vdz} is the signal model, which is discussed at the end of this section.

\subsection{Measurement channels and noise model}\label{sec:noise}
LISA is a triangular constellation of three spacecraft separated by $L = 2.5\times10^{9}\,$m. GWs are detected through the phase of laser beams exchanged between free-falling test masses on different spacecraft. The raw link measurements are swamped by laser frequency noise, which is removed on the ground by forming suitable time-delayed combinations of the links, known as Time-Delay Interferometry (TDI)~\cite{Armstrong_1999,Tinto:2003vj,Vallisneri:2005ji,Muratore:2020mdf,Tinto:2020fcc}. Throughout, we idealise the constellation as a rigid equilateral triangle with the same noise level on every link. This justifies using first-generation TDI and the orthogonal A, E and T combinations~\cite{Hogan:2001jn,Adams:2010vc}, for which the spectral densities of both signal and noise have no off-diagonal components. Relaxing these assumptions (unequal but static arms, different noise levels in the links) has a negligible effect on \GWB{} reconstruction~\cite{Hartwig:2023pft,Kume:2024sbu}, while time-varying arms would require second-generation TDI~\cite{Muratore:2021uqj,Hartwig:2021mzw}. At low frequencies, the T channel has a strongly suppressed GW response, so it effectively monitors some noise components.\footnote{This property is lost for a non-ideal constellation; see Ref.~\cite{Muratore:2022nbh} for alternative noise-dominated combinations.}

Two effective noise sources are included: acceleration noise of the test masses (TM) and read-out noise of the optical metrology system (OMS), whose single-link spectra are~\cite{Colpi:2024xhw}
\begin{align}
\label{eq:TM_noise_def}
S^{\rm TM}(f,A) & = 7.7\times 10^{-46}\,{\rm s}\; A^2 \left( \frac{f_c}{f} \right)^2 \left[1 + \left(\frac{0.4\,{\rm mHz}}{f}\right)^2\right]\left[1 + \left(\frac{f}{8\,{\rm mHz}}\right)^4\right] , \\
\label{eq:OMS_noise_def}
S^{\rm OMS}(f,P) & = 1.6 \times 10^{-43}\,{\rm s}\; P^2 \left( \frac{f}{f_c} \right)^2 \left[1 + \left(\frac{2\,{\rm mHz}}{f}\right)^4 \right] ,
\end{align}
where $f_c = c/(2\pi L) \simeq 19\,$mHz, and the dimensionless amplitudes take the reference values $A = 3$ and $P = 15$. After propagation through the TDI transfer functions~\cite{Flauger:2020qyi,Hartwig:2023pft}, and defining $x \equiv f/f_c$, the noise auto-spectra in the (diagonal) AET basis read
\begin{align}
N_{\rm AA}(f) = N_{\rm EE}(f) &= 8 \sin^2 x \Big\{ 4 \left(1 + \cos x + \cos^2 x\right) S^{\rm TM}(f,A)  + \nonumber \\
    & \qquad + \left(2 + \cos x\right) S^{\rm OMS}(f,P) \Big\} , \label{eq:psdAA} \\
N_{\rm TT}(f) &= 16 \sin^2 x \Big\{ 2 \left(1 - \cos x\right)^2 S^{\rm TM}(f,A) + \nonumber \\
    & \qquad + \left(1 - \cos x\right) S^{\rm OMS}(f,P) \Big\} . \label{eq:psdTT}
\end{align}
An isotropic background with energy density $\Omega_{\rm GW}(f)$ contributes to the auto-correlation of the signal in channel $i$ the power $\mathcal{R}_{ii}(f)\, 3H_0^2\,\Omega_{\rm GW}(f)/(4\pi^2 f^3)$, with $\mathcal{R}_{ii}$ the sky-averaged response of that channel~\cite{Robson:2018ifk,Flauger:2020qyi}. It is convenient to compare everything in units of $h^2\Omega_{\rm GW}$, so we rescale the noise accordingly and write the total model spectrum in the autocorrelation for channel $i$ as
\begin{equation}
\label{eq:model_spectrum}
\mathcal{D}_{ii}(f,{\bm \theta}) = \mathcal{R}_{ii}(f) \left[ h^2\Omega_{\rm GW}^{\rm SIGW}(f,{\bm \theta}_{\rm cosmo}) + h^2\Omega_{\rm GW}^{\rm Gal}(f,\alpha_{\rm Gal}) + h^2\Omega_{\rm GW}^{\rm Ext}(f,\alpha_{\rm Ext}) \right] + N^\Omega_{ii}(f;A,P)\,,
\end{equation}
where $N^\Omega_{ii} \equiv 4\pi^2 f^3 N_{ii}/[3 (H_0/h)^2]$ is the noise expressed as an equivalent energy density, and the two astrophysical terms are described next.

\subsection{Astrophysical foregrounds}\label{sec:foreground}
We assume that all resolvable sources and instrumental glitches have already been removed from the data by the LISA global fit~\cite{Littenberg:2023xpl,Strub:2024kbe,Katz:2024oqg}, so that the residual is a sum of stationary, Gaussian and mutually uncorrelated stochastic components.\footnote{See Ref.~\cite{Alvey:2023npw} for a simulation-based approach that does not rely on this assumption.} Besides the instrumental noise and the cosmological signal, the residual contains two confusion foregrounds from unresolved binaries~\cite{LISA:2022yao,Babak:2023lro}.

The first is produced by white-dwarf binaries in the Milky Way. We describe its sky- and time-averaged spectrum with the fit of Ref.~\cite{Karnesis:2021tsh},
\begin{equation}\label{eq:gal}
h^2\Omega^{\rm Gal}_{\rm GW}(f) = \frac{10^{\alpha_{\rm Gal}}}{2} \left(\frac{f}{\rm Hz}\right)^{2/3} e^{-(f/f_1)^{1.56}} \left[1+\tanh\frac{f_{\rm knee}-f}{f_2}\right] ,
\end{equation}
where $f_2 = 6.7\times10^{-4}\,$Hz, while $f_1$ and $f_{\rm knee}$ decrease with the mission duration as more binaries become resolvable, $\log_{10}(f_1/{\rm Hz}) = -0.15\log_{10}(T_{\rm obs}/{\rm yr}) - 2.72$ and $\log_{10}(f_{\rm knee}/{\rm Hz}) = -0.37\log_{10}(T_{\rm obs}/{\rm yr}) - 2.49$. Our reference amplitude is $\alpha_{\rm Gal} = -7.84$. By averaging over the yearly modulation induced by the orbital motion, we discard information that could help disentangle this component~\cite{Adams:2013qma,Mentasti:2023uyi,Hindmarsh:2024ttn}, so our treatment is conservative. Possible departures from Gaussianity of this foreground~\cite{Buscicchio:2024wwm,Karnesis:2024pxh,Rosati:2024lcs} are also neglected.

The second foreground is the extragalactic background from stellar-mass black hole and neutron star binaries, whose amplitude is anchored to the ground-based measurement of the merger rates~\cite{KAGRA:2021duu,KAGRA:2021kbb}. During the inspiral, it is well approximated by
\begin{equation}\label{eq:ext}
h^2\Omega^{\rm Ext}_{\rm GW}(f) = 10^{\alpha_{\rm Ext}} \left(\frac{f}{\rm mHz}\right)^{2/3} ,
\end{equation}
and extrapolating the LIGO-Virgo-KAGRA estimate down to millihertz frequencies~\cite{Babak:2023lro} gives $\alpha_{\rm Ext} = -12.38$. We ignore other, more uncertain, extragalactic populations such as extreme mass-ratio inspirals~\cite{Pozzoli:2023kxy} or extragalactic white-dwarf binaries~\cite{Staelens:2023xjn,Hofman:2024xar}.

\subsection{Synthetic data, likelihood and sampling}\label{sec:data_analysis}

We simulate $T_{\rm obs} = 4\,$yr of data, split into $N_d = 126$ chunks of $10^6\,$s ($\simeq11.6$ days) each, which sets a frequency resolution of $\Delta f = 10^{-6}\,$Hz over the band $3\times10^{-5}\,{\rm Hz} \le f \le 0.5\,$Hz. For every chunk and every frequency, we draw independent Gaussian Fourier coefficients with variance given by the model spectrum \cref{eq:model_spectrum} at the fiducial parameters, and we average the resulting periodograms over the chunks. To speed up the likelihood evaluation, adjacent frequencies are then merged into coarser bins $f_{ii}^k$, using inverse-variance weights $n_{ii}^k$; the binned data $D_{ii}^k$ retain the statistical information of the full data set~\cite{Caprini:2019pxz,Flauger:2020qyi}.

Since averaged periodograms are not Gaussian distributed, we adopt the likelihood of~\cite{Flauger:2020qyi}, which combines a Gaussian and a log-normal term with weights $1/3$ and $2/3$,
\begin{equation}
\label{eq:full_likelihood}
-2\ln \mathcal{L}({\bm \theta}) = N_d \sum_{i={\rm A,E,T}} \sum_{k} n_{ii}^k \left\{ \frac{1}{3} \left[ 1 - \frac{D_{ii}^k}{\mathcal{D}_{ii}(f_{ii}^k,{\bm \theta})} \right]^2 + \frac{2}{3} \ln^2 \frac{\mathcal{D}_{ii}(f_{ii}^k,{\bm \theta})}{D_{ii}^k} \right\} ,
\end{equation}
up to a parameter-independent constant. Finally, we sample the full parameter space ${\bm \theta} = \{{\bm \theta}_{\rm cosmo}, \alpha_{\rm Gal}, \alpha_{\rm Ext}, A, P\}$. The foreground amplitudes are sampled with uniform priors on their logarithms $\alpha_{\rm Gal}$ and $\alpha_{\rm Ext}$, whereas the instrumental-noise amplitudes $A$ and $P$ are sampled with uniform priors on their linear values. The same noise and foreground templates are used to generate and to fit the data.\footnote{A mismatch between the true noise and its model would bias the inference; the effect of freeing the shape parameters of the foregrounds is studied in Ref.~\cite{Kume:2024sbu}.}

To characterise the strength of an injected signal, we quote its optimal signal-to-noise ratio with respect to the instrumental noise,
\begin{equation}
\label{eq:SNR_def}
{\rm SNR}^2 = T_{\rm obs} \sum_{i={\rm A,E,T}} \int_{f_{\rm min}}^{f_{\rm max}} {\rm d}f \left[ \frac{\mathcal{R}_{ii}(f)\, h^2\Omega_{\rm GW}^{\rm SIGW}(f)}{N^\Omega_{ii}(f)} \right]^2 ,
\end{equation}
with $f_{\rm min} = 3\times10^{-5}\,$Hz and $f_{\rm max} = 0.5\,$Hz. This expression neglects the contribution of the signal itself to the variance and therefore holds only in the weak-signal limit, $h^2\Omega_{\rm GW}\ll h^2\Omega_{\rm noise}$ at all frequencies~\cite{Schmitz:2026sur}. Near the peak of the louder signals considered below this condition is violated, so the quoted SNRs overestimate the optimal SNR and serve only to compare the injections.

The constant-$w$ likelihood is fast at around $25$\,ms per evaluation, so we sample it with the modified version of \texttt{CosmoMC} that is implemented in \texttt{cobaya}~\cite{Torrado:2020dgo,Lewis:2002ah,Lewis:2013hha}. The finite-transition likelihood instead costs $\mathcal{O}(10^2)$\,s per evaluation, because every call requires the expensive \texttt{C++} kernel solver described in \cref{sec:sk-numerics}. We therefore use \texttt{GPry}~\cite{Gammal:2022eob,Torrado:2023cbj}, which builds a Gaussian-process (GP) surrogate of the log-posterior from a few hundred to a few thousand evaluations. The surrogate is evaluated using the nested sampler \texttt{PolyChord}~\cite{polychord1,polychord2}. All priors are uniform and chosen so they contain the mass of the posterior unless specified otherwise. The corner plots have been generated with \texttt{GetDist}~\cite{Lewis:2019xzd}.

\section{Results}\label{sec:results}

We now apply the pipeline described in \cref{sec:LISA_inference} to five injected signals. For the first two, we assume a constant-$w$ epoch and a log-normal enhanced primordial curvature spectrum. The two injections differ in amplitude and peak position (\cref{sec:constw}). For the remaining three, we consider a finite eMD--RD transition with a cutoff, nearly scale-invariant primordial spectrum (\cref{sec:res-pearce}), a log-normal peak (\cref{sec:res-lognormal}) and the spectator-curvaton spectrum (\cref{sec:res-curvaton}). In the curvaton scenario, the same field gives rise to both the enhanced small-scale power and the eMD era (\cref{app:curvaton}). In all cases, we use the same noise and foreground templates to generate and fit the data, as described in \cref{sec:noise,sec:foreground}.

For each injection, we show the posterior predictive distribution of the spectrum and the marginal posteriors of the signal parameters. We compare $60$ of the $200$ posterior draws of the SIGW spectrum, the two foregrounds and the AA and TT noise spectra with the injected components. The shaded band in the upper panel is the $90\%$ credible band of the SIGW spectrum, computed at each frequency from all $200$ draws. The lower panel shows the absolute fractional residual of the SIGW draws relative to the injection, shaded up to its $95$th percentile at each frequency. The full posteriors, including the foreground and noise parameters, are shown in \cref{app:full_corners}. Throughout, we express $T_R$ in GeV when taking its logarithm.

\subsection{Constant-$w$ epoch}\label{sec:constw}

\paragraph{Injection.} We take as a benchmark a log-normal peak in the primordial spectrum on top of the nearly scale-invariant spectrum at large scales, which is negligible on the scales probed by LISA and is therefore omitted,
\begin{equation}\label{eq:PLN}
\mathcal{P}^{\rm LN}_{\zeta}(q) = \frac{A_{\rm LN}}{\sqrt{2\pi\Delta^2}} \exp\left[-\frac{\ln^2(q/k_*)}{2\Delta^2}\right]\, ,
\end{equation}
sourcing the induced GWs during an epoch with constant equation of state $w$ and $c_s^2=w$. We assume that the constant-$w$ era ends at a scale $k_{\rm rh}$ below the LISA band, so that every observed mode was sourced during that era and carries the factor $(k/k_{\rm rh})^{-2b}$ of \cref{eq:sk-constant-w-omega-reheating}. The amplitude $A_{\rm LN}$ and the reheating scale $k_{\rm rh}$ then enter only in combination. This makes it convenient to define an effective amplitude $A_{\rm LN}^{\rm eff}$ and an arbitrary reference scale $k_{\rm ref}$ that absorbs the unknown reheating scale,
\begin{equation}
  A_{\rm LN}^{\rm eff} \equiv A_{\rm LN}\left(\frac{k_{\rm rh}}{k_{\rm ref}}\right)^b \, .
  \label{eq:Aeff}
\end{equation}
We set $k_{\rm ref}$ to the injected value of $k_*$, that is $10^{-2}\,{\rm s^{-1}}$ for the quieter signal and $10^{-1.5}\,{\rm s^{-1}}$ for the louder one.

We inject two signals with $w=1/3$ and $\Delta=0.5$ that differ in amplitude and peak position. The quieter signal has $\log_{10}A_{\rm LN}^{\rm eff}=-2.5$ and $\log_{10}(k_*/{\rm s^{-1}})=-2$, and the louder one has $\log_{10}A_{\rm LN}^{\rm eff}=-2$ and $\log_{10}(k_*/{\rm s^{-1}})=-1.5$. For the quieter signal, the infrared and ultraviolet tails of the SIGW spectrum fall below the instrumental noise and the galactic foreground, while for the louder signal the peak and both tails are resolved. We sample the signal and the foreground/noise parameters
\begin{equation*}
  \bigl\{\log_{10}A_{\rm LN}^{\rm eff},\ \log_{10}k_*,\ \log_{10}\Delta,\ w\bigr\} \quad\text{and}\quad \bigl\{\alpha_{\rm Gal},\ \alpha_{\rm Ext},\ A,\ P\bigr\}.
\end{equation*}
For the quieter signal, we sample the posterior in a reparameterised space.\footnote{This posterior is a long, curved ridge in the $(w,\log_{10}k_*)$ plane, along which a Metropolis--Hastings chain mixes slowly. We therefore sample $\log_{10}A_{\rm LN}^{\rm eff}$, $\log_{10}k_*$, $\log_{10}\Delta$ and $\alpha_{\rm Gal}$ after subtracting their value along the profile-likelihood ridge in $w$.}

\begin{figure}[!t]
    \centering
    \includegraphics[width=0.49\linewidth]{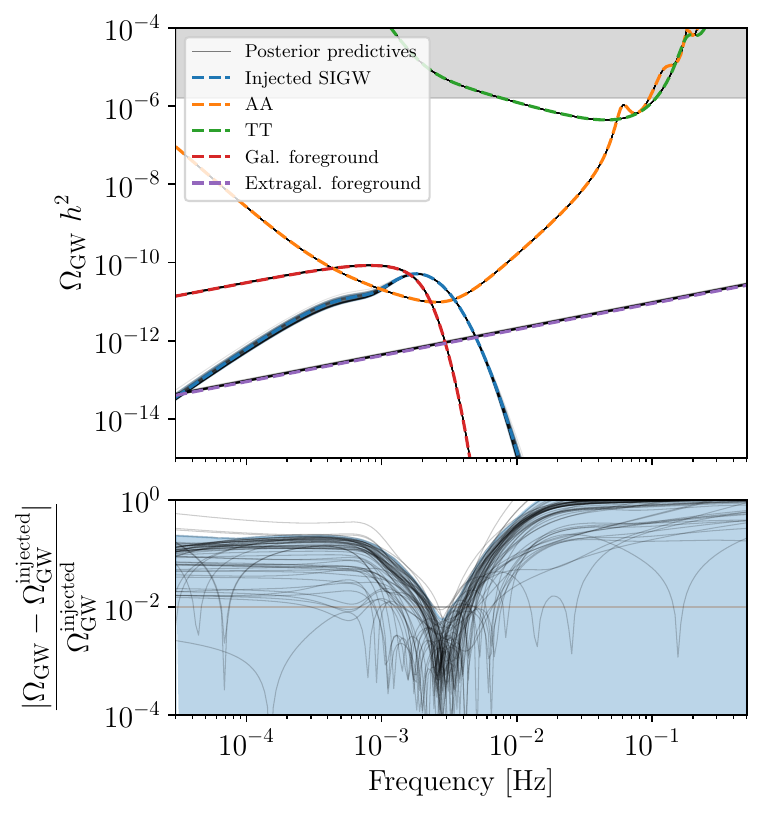}
    \includegraphics[width=0.49\linewidth]{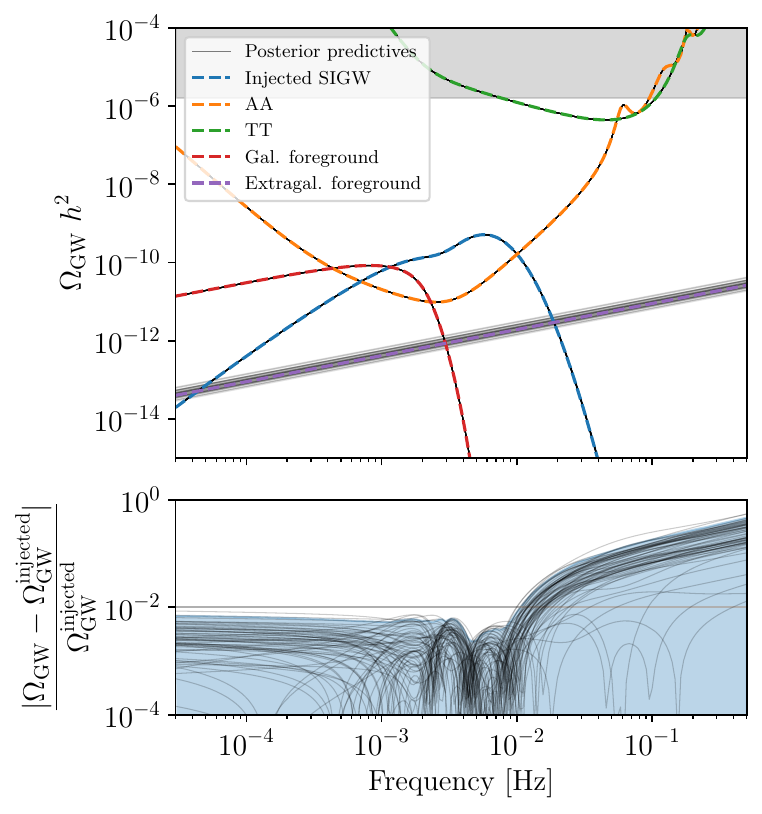}
    \includegraphics[width=0.49\linewidth]{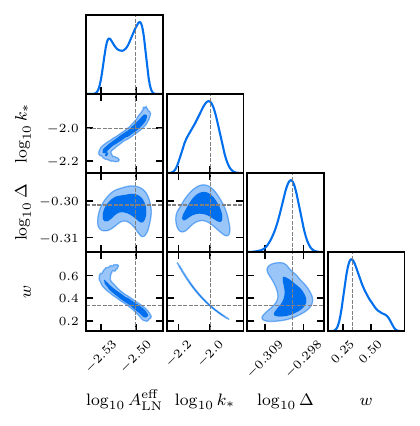}
    \includegraphics[width=0.49\linewidth]{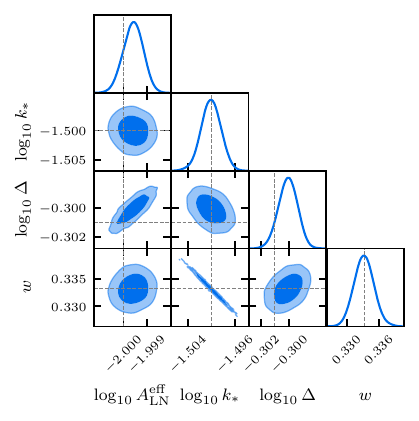}
    \caption{Posterior predictive distributions (top) and posterior distributions of the signal parameters (bottom) for the log-normal spectrum of \cref{eq:PLN} injected during a constant-$w$ epoch. The quieter signal (left) has $\log_{10}A^{\rm eff}_{\rm LN}=-2.5$ and $\log_{10}k_*=-2$, and the louder signal (right) has $\log_{10}A^{\rm eff}_{\rm LN}=-2$ and $\log_{10}k_*=-1.5$, both with $w=1/3$ and $\Delta=0.5$. Thin black lines are posterior draws, dashed lines are the injected components, and the grey region marks the BBN bound. The blue band in the upper panels is the $90\%$ credible band of the SIGW spectrum; the lower panels show the absolute fractional residual of the SIGW draws, shaded up to its $95$th percentile. Contours show the $68\%$ and $95\%$ CL, with the injected values as dashed lines. The scale $k_*$ is given in ${\rm s^{-1}}$, with $k=2\pi f$.}
    \label{fig:quiet_vs_loud}
\end{figure}

\paragraph{Recovery.} \Cref{fig:quiet_vs_loud} shows the posterior predictive distribution and the posterior distribution of the signal parameters for the two signals. The amplitude and width of the peak are accurately reconstructed in both cases, with $\log_{10}A_{\rm LN}^{\rm eff}=-2.508\pm0.012$ and $\log_{10}\Delta=-0.302\pm0.003$ for the quieter signal, and $\log_{10}A_{\rm LN}^{\rm eff}=-1.9996\pm0.0004$ and $\log_{10}\Delta=-0.3001\pm0.0007$ for the louder one.

The constraints on $w$, however, differ. For the louder signal, the equation of state is constrained to a precision better than one per cent, $w=0.3332\pm0.0018$. For the quieter signal, the posterior has a median of $w=0.378$, with a $68\%$ ($95\%$) interval $[0.288,0.533]$ ($[0.235,0.665]$). The $(w,\log_{10}k_*)$ panels of \cref{fig:quiet_vs_loud} show a strong anticorrelation between the two parameters in both cases, although the allowed region is considerably smaller for the louder signal.

This degeneracy follows from the resonance of the kernel. For a narrow source, both scalar modes carry $uk\simeq vk\simeq k_*$, which places the resonant enhancement at $k\simeq2\sqrt w\,k_*$. The peak position, which is well constrained in both cases, therefore primarily constrains the product $\sqrt w\,k_*$. The shape of the spectrum away from the resonance partially breaks this degeneracy, since the $w$-dependence of $\mathcal K_w$ and the tilt $(k/k_{\rm ref})^{-2b}$ of \cref{eq:sk-constant-w-omega-reheating,eq:Aeff} modify the slopes of the tails.

These results are consistent with Ref.~\cite{Ghaleb:2025xqn}, where $w$ was recovered with high precision for sharply peaked spectra, owing to the sensitivity of the resonant feature of $\Omega_{\rm GW}$ to $w$, while degeneracies between $w$ and the shape of $\mathcal P_\zeta$ appeared for spectra lacking such features. A related degeneracy was found in Ref.~\cite{Yang:2026rwq} with NANOGrav 15-year data, where the reheating frequency, left free, is degenerate with $w$ through the position of the infrared knee of the spectrum, and broad spectra erase most of the information on $w$. In our setup, the transition to radiation domination lies below the LISA band, so its scale is absorbed into $A_{\rm LN}^{\rm eff}$, and the relevant degeneracy is instead between $w$ and the peak scale, through the position of the resonance.

For the quieter signal, the posterior on $w$ remains compatible with radiation domination at $68\%$ CL. A detection of such a signal alone would therefore be insufficient to establish a non-standard equation of state. For the louder signal, departures from $w=1/3$ larger than $0.01$ would be excluded at $5\sigma$.

\subsection{Finite transition with a scale-invariant source}\label{sec:res-pearce}

\paragraph{Injection.} When an eMD era ends through a finite transition (\cref{sec:sk-background}), the induced signal depends on how fast the transition is. A rapid transition resonantly enhances the GWs sourced by modes that entered the horizon during the eMD era, while a gradual one suppresses them, since the potential decays before the transition ends (see \cref{sec:sk-scalar-match}). We take as a benchmark a cutoff, nearly scale-invariant spectrum,
\begin{equation}\label{eq:Ppearce}
\mathcal{P}_\zeta(q) = A_s\left(\frac{q}{k_{\rm piv}}\right)^{n_s-1}\Theta(k_{\max}-q), \qquad k_{\rm piv}=0.05\,{\rm Mpc}^{-1}.
\end{equation}
The cutoff removes modes that become non-linear during the eMD era~\cite{Inomata:2019ivs}. We fix $\widetilde k_{\max}=k_{\max}\eta_R=450$, and inject $A_s=2.1\times10^{-9}$ and $n_s=0.97$, in agreement with the Planck CMB constraints~\cite{Planck:2018jri}.

\begin{figure}[!t]
    \centering
    \includegraphics[width=0.76\linewidth]{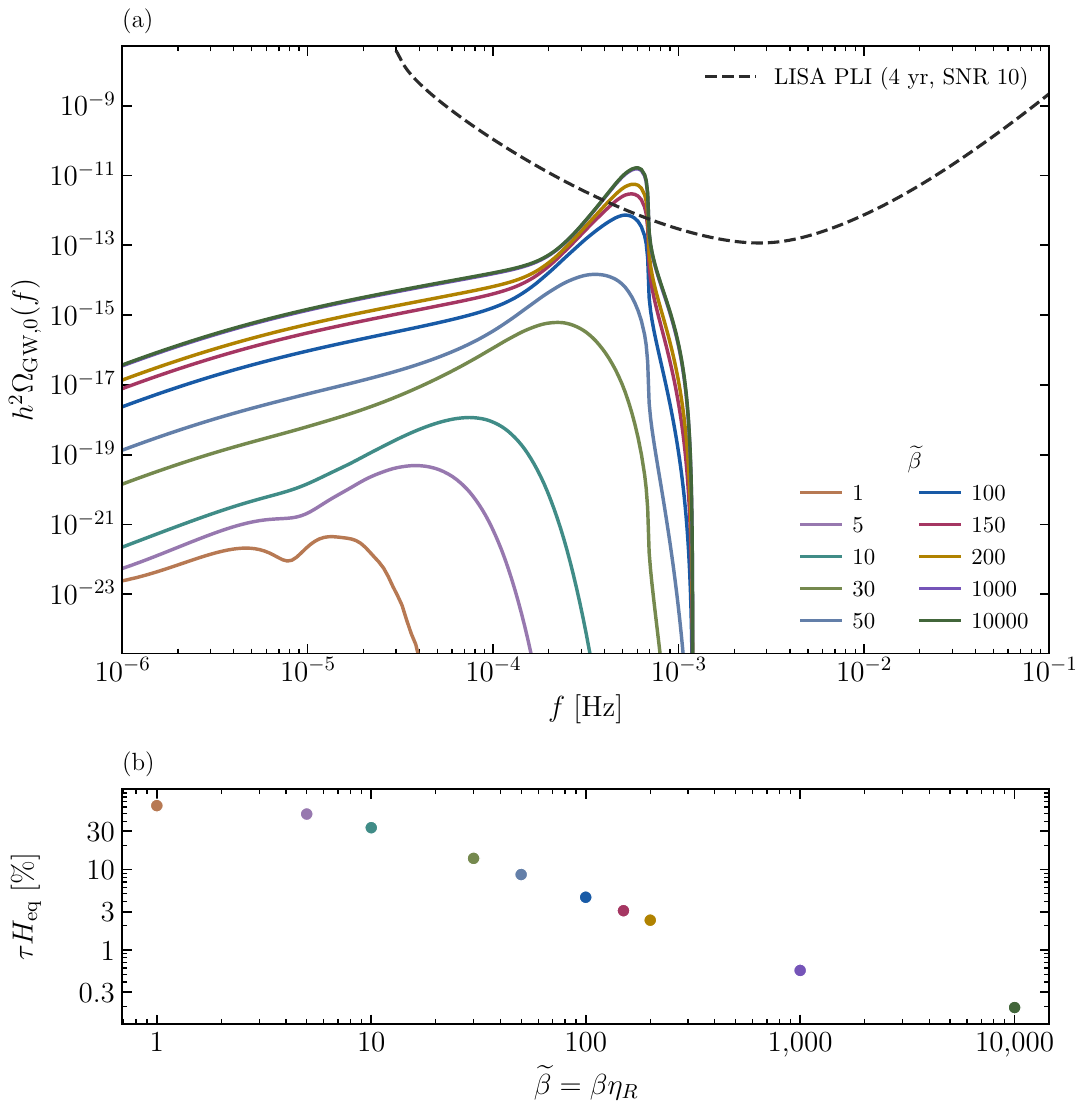}
    \caption{Dependence of the induced GW spectrum and of the matter-depletion duration on the transition speed parameter $\widetilde\beta$. \textbf{(a)} Present-day spectra $h^2\Omega_{\rm GW,0}(f)$ for the scalar source of \cref{eq:Ppearce}, with $A_s=2.1\times10^{-9}$, $n_s=0.97$, $\widetilde k_{\max}=450$ and $T_R=100\,\mathrm{GeV}$. The dashed line shows the LISA power-law-integrated sensitivity for four years of observation at a reference $\mathrm{SNR}=10$. \textbf{(b)} Proper matter-depletion duration $\tau$ as a percentage of the Hubble time at matter--radiation equality, as defined in \cref{eq:sk-decay-duration}. Colours identify the same values of $\widetilde\beta$ in both panels.}
    \label{fig:sk-omega-sharpness}
\end{figure}

\Cref{fig:sk-omega-sharpness}(a) shows the present-day SIGW spectra for transitions of different durations, from $\widetilde\beta=1$ to $\widetilde\beta=10^4$. The resonant peak grows as the transition becomes sharper and the spectrum approaches the instantaneous-transition limit. In all cases, the cutoff of the primordial spectrum fixes the upper edge of the GW spectrum at $f_{\rm cut}=ck_{\max}/\pi\simeq1.2\,{\rm mHz}$.

At fixed $T_R$, increasing $\widetilde\beta=\beta\eta_R$ narrows the conformal-time rise of the decay rate in \cref{eq:sk-decay-physical}. Since $\widetilde\beta$ is a parameter of this phenomenological profile, we translate it into a physical duration of matter depletion, measured from the evolved background. Following Ref.~\cite{Pearce:2023kxp}, we define $\tau$ as the proper time between $\eta_{0.99}$ and $\eta_{1/e}$, at which the comoving matter density $a^3\rho_m$ has fallen to $99\%$ and $1/e$ of its initial value, respectively. In units of the Hubble time at equality, it reads
\begin{equation}
  \tau H_{\rm eq} = H_{\rm eq}\int_{\eta_{0.99}}^{\eta_{1/e}} a(\eta)\,\mathrm{d}\eta, \qquad H_{\rm eq}=\frac{\mathcal H(\eta_{\rm eq})}{a(\eta_{\rm eq})},
  \label{eq:sk-decay-duration}
\end{equation}
where $\eta_{\rm eq}$ is the time of matter--radiation equality at the end of the eMD era in each history.

\Cref{fig:sk-omega-sharpness}(b) shows $\tau H_{\rm eq}$ as a function of $\widetilde\beta$. The duration falls from about $63\%$ of a Hubble time at $\widetilde\beta=1$ to $4.5\%$ at $\widetilde\beta=100$ and $0.19\%$ at $\widetilde\beta=10^4$. The spectra for $\widetilde\beta=10^3$ and $10^4$ nearly coincide, even though the matter-depletion duration falls from $0.56\%$ to $0.19\%$ of the Hubble time at equality.

To estimate the sensitivity of LISA to the transition speed, we evaluate the four-year SNR of \cref{eq:SNR_def} with the LISA channel responses and instrumental noise of \cref{sec:noise}. Among the values of $\widetilde\beta$ shown in \cref{fig:sk-omega-sharpness}, the smallest that exceeds our reference threshold of $\mathrm{SNR}=10$ is $\widetilde\beta=150$, with $\mathrm{SNR}\simeq12.6$ and a matter-depletion duration of $3.1\%$ of the Hubble time at equality.

We inject a signal with $\widetilde\beta=282$ ($\log_{10}\widetilde\beta=2.45$) and $T_R=100\,\mathrm{GeV}$. For this value of $\widetilde\beta$, the resonant enhancement is large enough to make the signal detectable, with $\mathrm{SNR}\simeq39$, but the spectrum has yet to reach the instantaneous-transition limit.

Since $n_s$ and $\widetilde k_{\max}$ are nearly degenerate with $A_s$ and $T_R$, we hold them fixed and sample the signal parameters
\begin{equation*}
  \bigl\{\log_{10}A_s,\ \log_{10}\widetilde\beta,\ \log_{10}T_R\bigr\},
\end{equation*}
as well as the two foreground and two noise parameters. The upper bound of the prior on $\log_{10}\widetilde\beta$ is set at $\widetilde\beta=10^4$, deep in the saturated regime.

\begin{figure}
    \centering
    \includegraphics[width=0.49\linewidth]{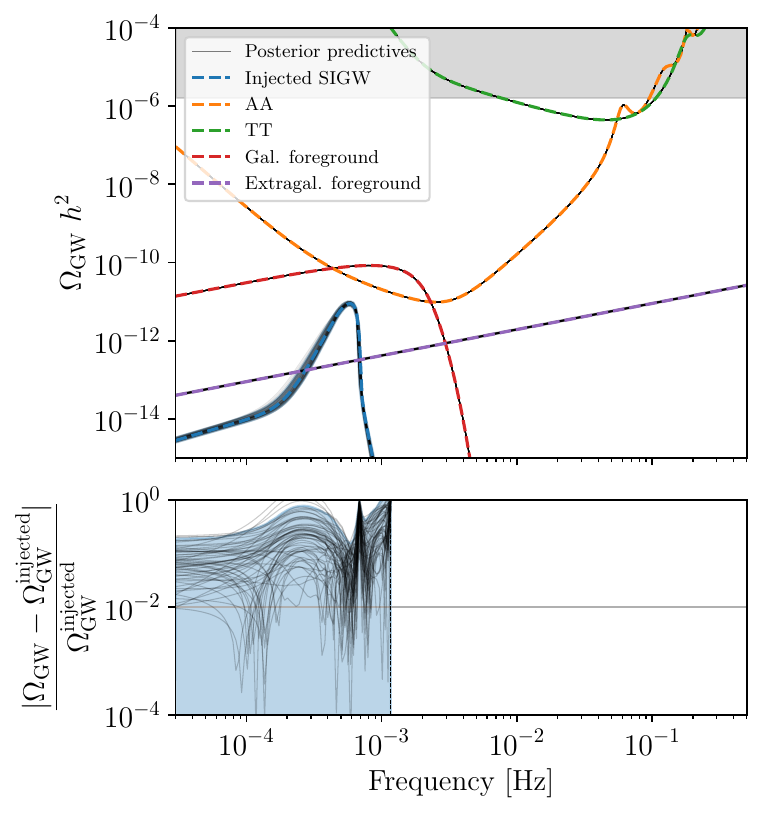}
    \includegraphics[width=0.49\linewidth]{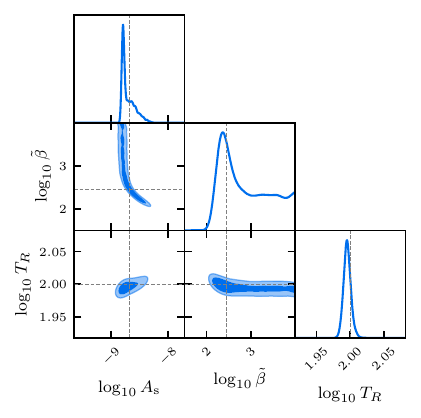}
    \caption{Same as \cref{fig:quiet_vs_loud}, for a finite eMD--RD transition with the cutoff scale-invariant source of \cref{eq:Ppearce}, injected at $A_s=2.1\times10^{-9}$, $\widetilde\beta=282$, $T_R=100\,\mathrm{GeV}$, $\widetilde k_{\max}=450$ and $n_s=0.97$. \textbf{Left:} posterior predictive distribution. \textbf{Right:} posterior distribution of the signal parameters, with $T_R$ in GeV. The full posterior is shown in \cref{app:full_corners}.}
    \label{fig:pearce}
\end{figure}

\paragraph{Recovery.} \Cref{fig:pearce} shows the posterior predictive distribution and the posterior distribution of the signal parameters, obtained with \texttt{GPry}. The reheating temperature, which sets the position of the cutoff, is constrained to within $1.3\%$ ($\log_{10}T_R=1.9956\pm0.0056$). The amplitude is constrained only to within $-10\%/{+49\%}$ at $68\%$ CL ($\log_{10}A_s=-8.76^{+0.17}_{-0.05}$).

For $\widetilde\beta$, we obtain only a lower limit, $\log_{10}\widetilde\beta>2.20$ at $95\%$ CL. The posterior extends to the upper prior boundary. The parameters $A_s$ and $\widetilde\beta$ are strongly anticorrelated. A larger $A_s$ compensates for the suppression of the induced signal during a slower transition. LISA does not resolve the shape of the peak well enough to break this degeneracy, although the posterior predictive distribution shows that the spectrum itself is reconstructed.

For this benchmark, a finite eMD--RD transition can therefore produce a detectable signal even for a CMB-normalised, nearly scale-invariant primordial spectrum. With $\widetilde k_{\max}$ fixed, the reheating temperature can be measured, while $\widetilde\beta$ is constrained only from below.

\subsection{Finite transition with a log-normal peak}\label{sec:res-lognormal}

\paragraph{Injection.} We next inject a primordial spectrum with an intrinsic enhancement, the log-normal peak of \cref{eq:PLN} with $k_*=\widetilde k_s/\eta_R$, to test whether a peak in the primordial spectrum can be reconstructed separately from the resonant enhancement produced by the transition. The scalar spectrum reads
\begin{equation}\label{eq:PLN-tilde}
\mathcal{P}_\zeta(q) = \frac{A_{\rm LN}}{\sqrt{2\pi\Delta^2}} \exp\left[-\frac{\ln^2(q\eta_R/\widetilde k_s)}{2\Delta^2}\right] \Theta(k_{\max}-q)\, .
\end{equation}
We keep the cutoff at $\widetilde k_{\max}=450$, so that the spectrum again vanishes above $f_{\rm cut}=ck_{\max}/\pi\simeq1.2\,{\rm mHz}$, although the log-normal already falls off away from $\widetilde k_s$. The transition is the same as in \cref{sec:res-pearce}, with $\widetilde\beta=282$ and $T_R=100\,\mathrm{GeV}$. The source is injected at $\widetilde k_s=60$ ($\log_{10}\widetilde k_s=1.778$), $\Delta=0.5$ and $\log_{10}A_{\rm LN}=-6.3$. The amplitude is chosen to give a loud signal, with $\mathrm{SNR}\simeq446$.

The peak of the scalar spectrum is then $\mathcal P_\zeta\simeq4\times10^{-7}$, about four orders of magnitude below the $\mathcal P_\zeta\sim10^{-2}$ needed for a comparable signal in radiation domination, owing to the resonant enhancement at the end of the eMD era. We sample the five signal parameters
\begin{equation*}
  \bigl\{\log_{10}A_{\rm LN},\ \log_{10}\widetilde\beta,\ \log_{10}T_R,\ \log_{10}\widetilde k_s,\ \log_{10}\Delta\bigr\},
\end{equation*}
as well as the two foreground and two noise parameters.

\begin{figure}
    \centering
    \includegraphics[width=0.49\linewidth]{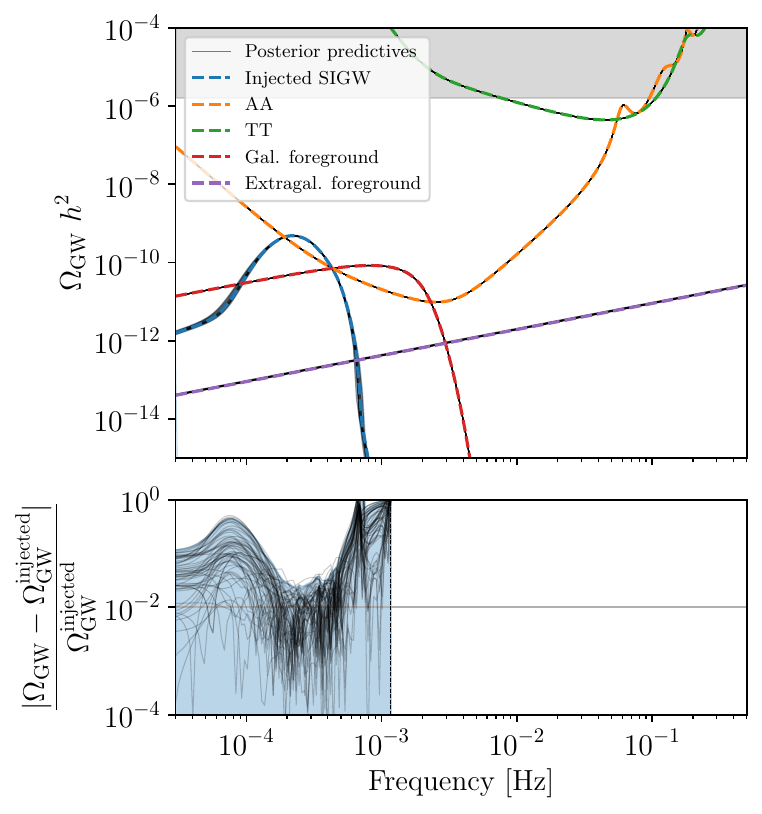}
    \includegraphics[width=0.49\linewidth]{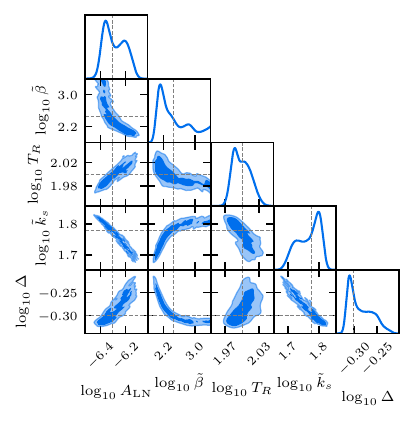}
    \caption{Finite eMD--RD transition with the log-normal source of \cref{eq:PLN-tilde}, injected at $\log_{10}A_{\rm LN}=-6.3$, $\widetilde k_s=60$, $\Delta=0.5$, $\widetilde\beta=282$ and $T_R=100$\,GeV. \textbf{Left:} posterior predictive distribution, as in \cref{fig:quiet_vs_loud}. \textbf{Right:} posterior distribution of the five signal parameters ($68\%$ and $95\%$ CL), sampled from the \texttt{GPry} surrogate, with $T_R$ in GeV and the injected values shown as dashed lines. The full posterior is shown in \cref{app:full_corners}.}
    \label{fig:lognormal}
\end{figure}

\paragraph{Recovery.} \Cref{fig:lognormal} shows the posterior predictive distribution and the posterior distribution of the signal parameters, obtained with \texttt{GPry}. The amplitude, reheating temperature, peak position and width are all well recovered, with $\log_{10}A_{\rm LN}=-6.287\pm0.083$, $\log_{10}T_R=1.999\pm0.015$, $\log_{10}\widetilde k_s=1.768\pm0.037$ and $\log_{10}\Delta=-0.287\pm0.026$ ($68\%$ CL). The reheating temperature is constrained to within $3.5\%$, less precisely than in \cref{sec:res-pearce} despite the larger SNR, because the cutoff now lies on the faint tail of the spectrum rather than at its peak. As for the scale-invariant source, we obtain only a lower limit on $\widetilde\beta$, $\log_{10}\widetilde\beta>2.01$ at $95\%$ CL, and its posterior extends to the upper prior boundary. The data are therefore compatible with the instantaneous-transition limit. The parameter $\widetilde\beta$ is correlated with both the width and the position of the primordial peak.

\subsection{Spectator curvaton}\label{sec:res-curvaton}

Finally, we take as a benchmark the stochastic spectator-curvaton scenario of \cref{app:curvaton}. A light spectator field acquires blue-tilted isocurvature fluctuations during inflation and can later drive an eMD era before decaying into radiation. The same field therefore provides a physical origin for both the enhanced small-scale scalar power and the eMD era. The model of \cref{app:curvaton} is a simplified version of the full model of Ref.~\cite{Kumar:2024hsi}, which has additional parameters that control the curvaton potential and the initial conditions. We inject a signal from this simplified model to reduce the number of free parameters.

\paragraph{Injection.} The injected signal has $\mathcal{P}_S(k_{\rm d})=3.5\times10^{-5}$ ($\log_{10}\mathcal{P}_S(k_{\rm d})=-4.456$), $n_S=0.367$ from the Fokker--Planck solution of \cref{eq:schro}, $\widetilde k_{\rm eMD}=48$ ($\log_{10}\widetilde k_{\rm eMD}=1.681$), $T_R=14.55$\,TeV ($\log_{10}T_R=4.163$) and $\widetilde\beta=16$ ($\log_{10}\widetilde\beta=1.204$). Here $k_{\rm d}\equiv\eta_R^{-1}=1.25\times10^{11}\,{\rm Mpc}^{-1}$, so that $\widetilde k_{\rm eMD}\equiv k_{\rm eMD}\eta_R$ sets the duration of the eMD era. The energy ratio at decay of \cref{eq:branches} is tied to it as $r_{\rm d}=0.4708\,\widetilde k_{\rm eMD}^2\simeq1085$. The signal has $\mathrm{SNR}\simeq90$.

The duration of the eMD era is chosen as long as possible while keeping the density perturbation at reheating within the linear regime, with $\delta(\eta_R)=0.97$, close to its limit. The source is truncated at $k_{\rm eMD}$ (\cref{app:curvaton}), so the spectrum vanishes above $f_{\rm cut}=ck_{\rm eMD}/\pi\simeq18.6$\,mHz. The transition is much slower than in \cref{sec:res-pearce,sec:res-lognormal}, with a matter-depletion duration $\tau H_{\rm eq}\simeq23\%$.

We fix $n_S$ at its injected value and sample the signal parameters
\begin{equation*}
  \bigl\{\log_{10}\mathcal{P}_S(k_{\rm d}),\ \log_{10}\widetilde\beta,\ \log_{10}T_R,\ \log_{10}\widetilde k_{\rm eMD}\bigr\},
\end{equation*}
as well as the two foreground and two noise parameters. Since the injected transition is much slower, the prior on $\widetilde\beta$ lies well below the saturated regime of the previous cases.

\begin{figure}
    \centering
    \includegraphics[width=0.49\linewidth]{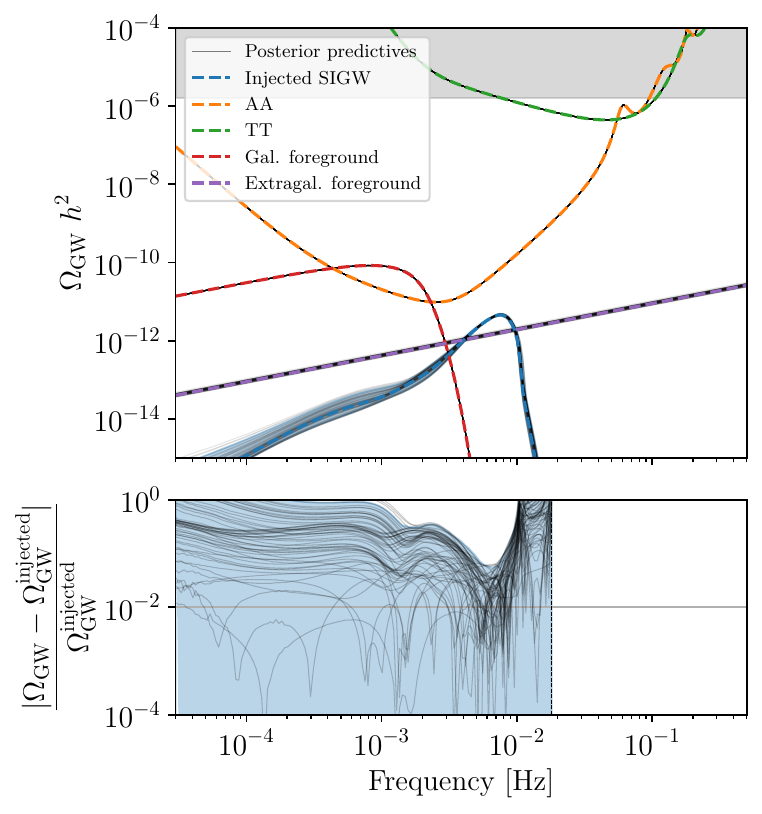}
    \includegraphics[width=0.49\linewidth]{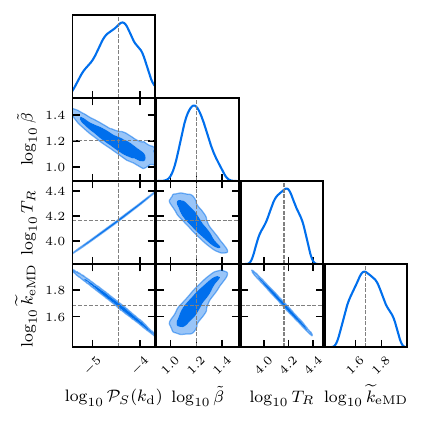}
    \caption{Spectator-curvaton benchmark of \cref{app:curvaton}, injected at $\mathcal{P}_S(k_{\rm d})=3.5\times10^{-5}$, $n_S=0.367$, $\widetilde k_{\rm eMD}=48$, $T_R=14.55$\,TeV and $\widetilde\beta=16$. \textbf{Left:} posterior predictive distribution, as in \cref{fig:quiet_vs_loud}. \textbf{Right:} posterior distribution of the four signal parameters ($68\%$ and $95\%$ CL), sampled from the \texttt{GPry} surrogate, with $T_R$ in GeV and the injected values shown as dashed lines. The full posterior is shown in \cref{app:full_corners}.}
    \label{fig:curvaton}
\end{figure}

\paragraph{Recovery.} \Cref{fig:curvaton} shows the posterior predictive distribution and the posterior distribution of the signal parameters, obtained with \texttt{GPry}. All four signal parameters are constrained, with $\log_{10}\mathcal{P}_S(k_{\rm d})=-4.49\pm0.40$, $\log_{10}\widetilde\beta=1.198\pm0.093$, $\log_{10}T_R=4.15\pm0.11$ and $\log_{10}\widetilde k_{\rm eMD}=1.70\pm0.11$. We therefore constrain $\widetilde\beta$ to within a factor $1.24$ at $68\%$ CL. This interval is conditional on the potential-only tensor source and the approximate curvaton transfer of \cref{app:curvaton}.

This is the tightest constraint on $\widetilde\beta$ in this work, although the signal is a factor $\sim5$ quieter than that of \cref{sec:res-lognormal}. The injected transition is slow enough for the LISA band to be sensitive to it. In the full posterior (\cref{app:full_corners}), $\widetilde\beta$ is also correlated with the amplitude of the extragalactic foreground.

The amplitude, reheating temperature and duration of the eMD era are strongly degenerate. Increasing $T_R$ shifts the spectrum to higher frequencies. A corresponding decrease in $\widetilde k_{\rm eMD}$ preserves the cutoff frequency, $f_{\rm cut}\propto\widetilde k_{\rm eMD}T_R$. At fixed observed frequency, a higher $T_R$ also reduces $k\eta_R$, suppressing the resonant enhancement. A larger $\mathcal P_S(k_{\rm d})$ compensates for this suppression. 

\subsection{Summary}\label{sec:res-summary}

In all five injections, the spectrum is reconstructed more precisely than the parameters that generate it. At the frequency where the injected spectrum peaks, the $90\%$ credible interval of the reconstructed spectrum has a relative width below $6\%$ for the two constant-$w$ signals and for the log-normal source with a finite transition, of about $10\%$ for the curvaton and of about $26\%$ for the cutoff scale-invariant source. The parameters can vary along degenerate directions that leave the observed peak unchanged.

For a constant equation of state, the position of the resonance constrains mainly the product $\sqrt w\,k_*$, and resolving the tails of the spectrum substantially tightens the constraint on $w$.

For the finite transition, the reheating temperature is constrained to within $1$--$4\%$ when the cutoff or the peak fixes the frequency scale. For the curvaton, where it is degenerate with $\widetilde k_{\rm eMD}$ and $\mathcal{P}_S$, it is constrained only to about $25\%$. The transition parameter $\widetilde\beta$ is constrained only when the injected transition is slow enough for the LISA band to be sensitive to it. For the curvaton, with $\widetilde\beta=16$, it is constrained to within a factor $1.24$. For the two injections with $\widetilde\beta=282$, we obtain only lower limits, $\log_{10}\widetilde\beta>2.20$ and $>2.01$ at $95\%$ CL, and the posteriors extend to the upper prior boundary. For all three finite-transition benchmarks, the joint posterior distributions are strongly non-Gaussian. A Fisher forecast around the injected parameters would therefore be unreliable, particularly for the two rapid transitions, for which only a lower bound on $\widetilde\beta$ can be obtained.

\section{Conclusions}
\label{sec:conclusions}

The spectrum of GWs induced by primordial curvature perturbations depends both on the primordial spectrum and on the expansion history of the Universe at the time of GW production. Since little is known about the expansion history between the end of inflation and BBN, an interesting question is to what extent a measurement of the induced GW spectrum can tell us about both. In this work, we have addressed this question for LISA, considering production during an epoch of constant equation of state $w$ and during a finite-duration transition from early matter to radiation domination.

To this end, we have extended \SIGWAY\ to include the analytical kernel for a constant-$w$ epoch, for which we use a Chebyshev expansion to speed up its evaluation. For finite eMD--RD transitions, we have developed \texttt{SIGWKernels}, a \texttt{C++} code that computes the kernel numerically, following the decay prescription of Ref.~\cite{Pearce:2023kxp}. We evolve the background, the scalar perturbations of matter and radiation and the tensor Green function through the transition, and match the numerical solutions to their analytical counterparts in radiation domination. By interpolating the scalar transfer functions and computing the Green function only once for each tensor mode, we avoid solving the perturbation equations for every pair of scalar modes entering the momentum integral. Using the \texttt{SGWBinner} pipeline, we perform Bayesian inference on five mock LISA signals, including instrumental noise and astrophysical foregrounds.

For a constant equation of state, we find that the effective amplitude and width of a log-normal peak in the primordial curvature spectrum are well reconstructed for both injections with $w=1/3$. The constraint on $w$, however, depends strongly on how much of the GW spectrum is resolved. For a sufficiently narrow primordial peak at $k_*$, the resonance occurs at $k\simeq2\sqrt{w}\,k_*$. A measurement of the peak position alone therefore leaves $w$ largely degenerate with the primordial peak scale. Resolving the infrared and ultraviolet tails, whose slopes depend on $w$, substantially alleviates this degeneracy, allowing us to determine $w$ with a precision better than one per cent for our louder benchmark. These findings are consistent with previous analyses of idealised data~\cite{Ghaleb:2025xqn} and of PTA data~\cite{Yang:2026rwq,Domenech:2024rks}, which also highlighted the difficulty of disentangling the primordial spectrum from the expansion history.

An eMD era offers the interesting possibility of producing a detectable GW signal even in the absence of an enhancement of the primordial curvature spectrum. We find that, for a sufficiently rapid transition to radiation domination, a CMB-normalised, nearly scale-invariant spectrum with a cutoff at $\widetilde k_{\max}=450$ can give rise to a signal detectable by LISA. For a log-normal primordial spectrum, the resonant enhancement at the end of the eMD era allows a peak amplitude of $\mathcal P_\zeta\simeq4\times10^{-7}$ to produce a signal comparable to that obtained for $\mathcal P_\zeta\sim10^{-2}$ in radiation domination.

For both primordial spectra, we find that the reheating temperature $T_R$ can be constrained at the per cent level when the dimensionless cutoff $\widetilde k_{\max}$ is fixed. The speed of the transition is considerably more difficult to measure. A slower transition suppresses GW production, which can be compensated for by increasing the amplitude of the primordial spectrum. Moreover, as the transition becomes sharper, the spectrum approaches the instantaneous-transition limit and becomes insensitive to further increases in $\widetilde\beta$. For both benchmarks, we therefore obtain only a lower bound on $\widetilde\beta$.

The situation is different for our spectator-curvaton benchmark, in which the same field gives rise to both the enhanced primordial perturbations and the eMD era. In this case, we truncate the primordial spectrum at the scale $k_{\rm eMD}$ associated with the onset of matter domination. Since the cutoff frequency scales as $f_{\rm cut}\propto\widetilde k_{\rm eMD}T_R$, the reheating temperature is degenerate with the duration of the eMD era and is constrained to about $25\%$. The slower transition in this benchmark, however, leaves a measurable imprint on the shape of the GW spectrum. We recover $\widetilde\beta$ to within a factor of about $1.2$ at $68\%$ CL, despite the signal being considerably quieter than that of the log-normal benchmark.

In all five cases, we find that the induced GW spectrum can be accurately reconstructed even when some of the parameters that determine it are poorly constrained. This is a consequence of the degeneracies discussed above, along which the parameters can vary considerably while leaving the observed peak nearly unchanged. For the two rapid transitions, the posteriors of $\widetilde\beta$ are strongly non-Gaussian. A Fisher forecast around the injected values would fail to capture the one-sided nature of these constraints, highlighting the importance of a full Bayesian analysis.

Our analysis can be extended in several directions. For the eMD--RD transition, we have neglected the contribution of the relative velocity between matter and radiation to the second-order tensor source~\cite{Kumar:2024hsi}. The importance of this contribution remains to be quantified as a function of the duration of the transition. Moreover, we have truncated the primordial spectrum at $k_{\max}$, thereby discarding the scalar modes that become non-linear during the eMD era. The GWs sourced by these scales were recently studied in Ref.~\cite{Domenech:2026svk}, which argues that the scalar-induced, Zel'dovich and $N$-body estimates describe a single source in different regimes, with a spectrum that is continuous across the non-linear scale. The contribution from scales beyond $k_{\max}$ could therefore modify the high-frequency part of the spectra considered here, and should be included in a complete treatment. For the curvaton, the transfer of isocurvature to curvature perturbations should be computed consistently with the gradual decay of the curvaton, and the onset of the eMD era should be modelled. The constraints obtained for this benchmark should therefore be understood within the approximations discussed in \cref{app:curvaton}.

More generally, it would be interesting to investigate SIGW production in thermal histories with a time-dependent equation of state. Steps in this direction are Ref.~\cite{Escriva:2024ivo}, which forecasts the LISA sensitivity to a smooth crossover beyond the Standard Model through SIGWs, and the recent Refs.~\cite{Franciolini:2026ner,Du:2026oim}, which treat the time-dependent equation of state of the Standard Model plasma across its crossovers; Ref.~\cite{Du:2026oim} also considers phase transitions beyond the Standard Model and finds that TeV-scale transitions would leave features in the LISA band. Beyond these cases, physically motivated examples include the sequence of kination, tracker and moduli-domination epochs expected in string compactifications~\cite{Apers:2024ffe}. One could also relax the adiabatic perfect-fluid relation $c_s^2=w$ and consider, for instance, a canonical scalar field with $c_s^2=1$.

On the data-analysis side, possible extensions include primordial non-Gaussianity and a joint analysis of LISA observations with those of ground-based detectors, such as the Einstein Telescope, or PTAs. For sufficiently broad signals, the wider frequency coverage could resolve the tails of the spectrum and thereby help break the degeneracy between the equation of state and the primordial peak scale. Of particular interest is the possibility of including constraints on the abundance of primordial black holes produced by the same enhanced perturbations directly in the inference, which could help break some of the degeneracies discussed here. We expect that the public release of \texttt{SIGWKernels} and the extensions to \SIGWAY\ presented here will facilitate such studies.

\section*{Acknowledgments}
A.G. and I.Z. are partially funded by the STFC grants ST/X000648/1 and UKRI 4243.
J.E. acknowledges support from the Estonian Research Council through the KOHTO44 project ``Bridging the gap between theory and observations in gravitational wave cosmology''.
G.F. acknowledges support from the Italian Ministero dell'Università e della Ricerca through the FIS 3 project FIS-2024-02546 ``PRIMAVERA'' (CUP C53C25001070001), the Departments of Excellence grant 2023--2027 ``Quantum Frontier'', as well as from Istituto Nazionale di Fisica Nucleare (INFN) through the Theoretical Astroparticle Physics (TAsP) project.
The work of M.P. is supported by the Comunidad de Madrid under the Programa de Atracción de Talento Investigador with number 2024-T1TEC-31343 and by the Spanish Ministerio de Ciencia, Innovación y Universidades (MICIU) / Agencia Estatal de Investigación (AEI) under project PID2025-173920NA-C22.
T.P. acknowledges financial support by the funding program ``MEDICUS'' of the University of Patras, Greece.

\appendix

\section{Special functions}
\label{app:sk-constant-w-special-functions}
\label{app:sfm-special-functions}

The momentum integral in \cref{eq:sk-common-spectrum} requires repeated evaluations of associated Legendre functions for a constant-$w$ epoch and of sine and cosine integrals for the radiation-era contribution after a finite eMD--RD transition. We describe how we reduce the cost of these evaluations.

\subsection{Constant-$w$ kernel}

We follow the conventions of Appendix~H of Ref.~\cite{Domenech:2021ztg}. The degrees and order of the associated Legendre functions in \cref{eq:sk-constant-w-legendre} are
\begin{equation}
 \nu\in\{b,b+2\},\qquad \mu=-b,\qquad b=\frac{1-3w}{1+3w}.
 \label{eq:sk-constant-w-legendre-indices}
\end{equation}
Denoting the Euler gamma function by $\Gamma_{\mathrm E}$, we write the regularised Gauss hypergeometric function as
\begin{equation}
 \mathbf F(A,B;C;z)= \frac{{}_2F_1(A,B;C;z)}{\Gamma_{\mathrm E}(C)}, \qquad C\notin\{0,-1,-2,\ldots\}.
 \label{eq:sk-constant-w-regularized-hypergeometric}
\end{equation}
For $-1<x<1$, the Ferrers function of the first kind is~\cite{DLMF}
\begin{equation}
 \mathsf P_\nu^\mu(x) = \left(\frac{1+x}{1-x}\right)^{\mu/2} \mathbf F\left( \nu+1,-\nu;1-\mu;\frac{1-x}{2} \right).
 \label{eq:sk-constant-w-ferrers-p}
\end{equation}
The Ferrers function of the second kind is
\begin{align}
 \mathsf Q_\nu^\mu(x) &= \frac{\pi}{2\sin(\pi\mu)} \Bigg[ \cos(\pi\mu)\,\mathsf P_\nu^\mu(x) - \frac{\Gamma_{\mathrm E}(\nu+\mu+1)} {\Gamma_{\mathrm E}(\nu-\mu+1)} \mathsf P_\nu^{-\mu}(x) \Bigg].
 \label{eq:sk-constant-w-ferrers-q}
\end{align}
For $0<w<1$, the only integer order is $\mu=0$, corresponding to radiation domination. The apparent singularity in \cref{eq:sk-constant-w-ferrers-q} is then removable and we use the limiting expression.

For $x>1$, we use Olver's normalisation of the associated Legendre function of the second kind~\cite{DLMF},
\begin{equation}
 \mathcal Q_\nu^\mu(x) = \frac{e^{-i\pi\mu}}{\Gamma_{\mathrm E}(\nu+\mu+1)} Q_\nu^\mu(x).
 \label{eq:sk-constant-w-olver-normalisation}
\end{equation}
For the degrees and order considered here this function is real and can be written as
\begin{align}
 \mathcal Q_\nu^\mu(x) &= \frac{\sqrt{\pi}\,(x^2-1)^{\mu/2}} {2^{\nu+1}x^{\nu+\mu+1}} \mathbf F\left( \frac{\nu+\mu+2}{2}, \frac{\nu+\mu+1}{2}; \nu+\frac32; \frac{1}{x^2} \right).
 \label{eq:sk-constant-w-olver-q}
\end{align}
The factor $1/\Gamma_{\mathrm E}(\nu+3/2)$ is included in $\mathbf F$. For the two degrees in \cref{eq:sk-constant-w-legendre-indices}, we have
\begin{equation}
 \Gamma_{\mathrm E}(\nu+\mu+1) =
 \begin{cases}
  1, & \nu=b,\quad\mu=-b,\\
  2, & \nu=b+2,\quad\mu=-b.
 \end{cases}
 \label{eq:sk-constant-w-olver-gamma-factors}
\end{equation}
This accounts for the relative factor of two multiplying $\mathcal Q_{b+2}^{-b}$ on the $y<-1$ branch of \cref{eq:sk-constant-w-legendre}.

Since $\nu+\mu=0$ or $2$, the Ferrers functions satisfy
\begin{equation}
 \mathsf P_\nu^{-b}(-x)=\mathsf P_\nu^{-b}(x), \qquad \mathsf Q_\nu^{-b}(-x)=-\mathsf Q_\nu^{-b}(x), \qquad \nu\in\{b,b+2\}.
 \label{eq:sk-constant-w-ferrers-parity}
\end{equation}
Both squared combinations of Ferrers functions in \cref{eq:sk-constant-w-legendre} can therefore be evaluated at $r=|y|$. For $y<-1$, the argument of the Olver functions is likewise $-y=|y|$.

We evaluate $\,{}_2F_1$ in \texttt{JAX}~\cite{jax2018github} by summing the Gauss series~\cite{DLMF},
\begin{equation}
 t_0=S_0=1,\qquad t_{n+1}=t_n\frac{(A+n)(B+n)}{(C+n)(n+1)}z,\qquad S_{n+1}=S_n+t_{n+1}.
 \label{eq:sfm-hypergeometric}
\end{equation}
For $|z|<1$, $S_n$ tends to $\,{}_2F_1(A,B;C;z)$ as $n\to\infty$. We work in double precision and stop when $|t_n|\leq10^{-15}$ for all arguments in a batch or after $5000$ iterations. The convergence can be slow near the resonance. For instance, the argument $z=1/r^2$ in \cref{eq:sk-constant-w-olver-q} approaches unity as $r\to1^+$. A few such points can thus determine the number of iterations for the entire batch.

For inference we instead interpolate the combination $\mathcal F_b(y)$ in \cref{eq:sk-constant-w-legendre}. To resolve its rapid variation near $r=1$, we use the logarithm of the distance $d=|1-r|$ and construct separate Chebyshev expansions on the two branches. For $r\geq1/2$ we write
\begin{equation}
 \ln\mathcal F_b(y)\simeq \sum_{i=0}^{N_b-1}\sum_{j=0}^{N_\ell-1}c_{ij}^{(\pm)} T_i(\hat b)\,T_j(\hat\ell),\qquad \ell=\ln d,
 \label{eq:sfm-chebyshev}
\end{equation}
where $T_i$ is the Chebyshev polynomial of the first kind and the hatted variables are mapped linearly to $[-1,1]$. The superscripts $-$ and $+$ refer to $r<1$ and $r>1$, respectively. For $r<1/2$ we instead expand $\mathcal F_b$ itself in $\hat b$ and in $r^2$ mapped linearly to $[-1,1]$, since $\mathcal F_b$ vanishes at $b=0$, $r=0$ and its logarithm is singular there. We determine the coefficients from the direct response at Chebyshev--Gauss--Lobatto nodes, using a term threshold of $10^{-16}$ and up to $60\,000$ iterations. At fixed $w$, we perform the sum over $i$ once per expansion. At each momentum point we then evaluate the remaining sum by Clenshaw's recurrence~\cite{DLMF} and exponentiate the result where the logarithm was fitted.

All expansions cover $-1/2\leq b\leq1$. For $r<1$ we use $(N_b,N_\ell)=(24,50)$ on $10^{-4}\leq d\leq1/2$ and $24\times10$ coefficients in $(b,r^2)$ for $r<1/2$. For $r>1$ we use $(N_b,N_\ell)=(16,40)$ on $10^{-4}\leq d\leq10^6-1$. For $d<10^{-4}$ we use the leading behaviour of $\mathcal F_b$ at the branch points, $\pi^2\mathcal F_b\simeq(p+q\,d^b)^2$ for $r>1$ and $\pi^2\mathcal F_b\simeq p^2+2pq\cos(\pi b)\,d^b+q^2d^{2b}$ for $r<1$, with $q=\Gamma_{\mathrm E}(-b)(2b+3)/(b+1)$ and $p=2^b\Gamma_{\mathrm E}(b)\left[1/\Gamma_{\mathrm E}(2b+1)+2(b+2)/\bigl((b+1)\Gamma_{\mathrm E}(2b+3)\bigr)\right]$. Towards $y\to1$ we evaluate this expression directly, rescaled to match the interpolation at $d=10^{-4}$. Towards the resonance, $y\to-1$, we integrate it in closed form over $d<10^{-4}$ and add the result to the scalar-pair integral.


\subsection{Finite eMD--RD transition}

The primitive of Kohri and Terada~\cite{Kohri:2018awv} used in \cref{eq:sk-tail-response} involves the sine and cosine integrals
\begin{equation}
 \operatorname{Si}(x)=\int_0^x\frac{\sin t}{t}\,\mathrm{d}t, \qquad \operatorname{Ci}(x)=-\int_x^\infty\frac{\cos t}{t}\,\mathrm{d}t, \qquad x>0.
 \label{eq:sfm-sici}
\end{equation}
For $x>0$ we use $\operatorname{Si}(-x)=-\operatorname{Si}(x)$ and $\operatorname{Re}\operatorname{Ci}(-x)=\operatorname{Ci}(x)$. One of the phase arguments vanishes at $u+v=\sqrt{3}$. The logarithmic singularities of the two endpoint contributions then cancel, since for $X_f>X_*>0$,
\begin{equation}
 \lim_{\alpha\to0}\left[ \operatorname{Ci}(|\alpha|X_f)-\operatorname{Ci}(|\alpha|X_*)\right] =\ln\frac{X_f}{X_*}, \qquad \alpha=1-\frac{u+v}{\sqrt{3}},
 \label{eq:sfm-ci-limit}
\end{equation}
where $X_j=k(\eta_j-\eta_{\rm RD}/2)$ for $j=*,f$. We use this limit at resonance.

Writing $q=|x|$, we separate the logarithmic term and approximate $\operatorname{Si}(q)$ and $\operatorname{Ci}(q)-\ln q$ by Chebyshev polynomials of degrees $28$, $28$ and $32$ on $[0,4]$, $[4,20]$ and $[20,40]$, respectively. We add $\ln q$ back after evaluating the polynomial. For $q>40$, we use the asymptotic expansions~\cite{DLMF}
\begin{align}
 \operatorname{Si}(q) &\simeq \frac{\pi}{2}-f(q)\cos q-g(q)\sin q, \nonumber\\
 \operatorname{Ci}(q) &\simeq f(q)\sin q-g(q)\cos q,
 \label{eq:sfm-asymptotic}
\end{align}
where we retain eight terms in each auxiliary function,
\begin{equation}
 f(q)\simeq\sum_{n=0}^{7}\frac{(-1)^n(2n)!}{q^{2n+1}}, \qquad g(q)\simeq\sum_{n=0}^{7}\frac{(-1)^n(2n+1)!}{q^{2n+2}}.
 \label{eq:sfm-fg}
\end{equation}
In \texttt{SIGWKernels} we evaluate the Chebyshev series by Clenshaw's recurrence and the asymptotic sums in Horner form.

\subsection{Accuracy and computational cost}

\begin{figure}[!t]
 \centering
 \includegraphics[width=\linewidth]{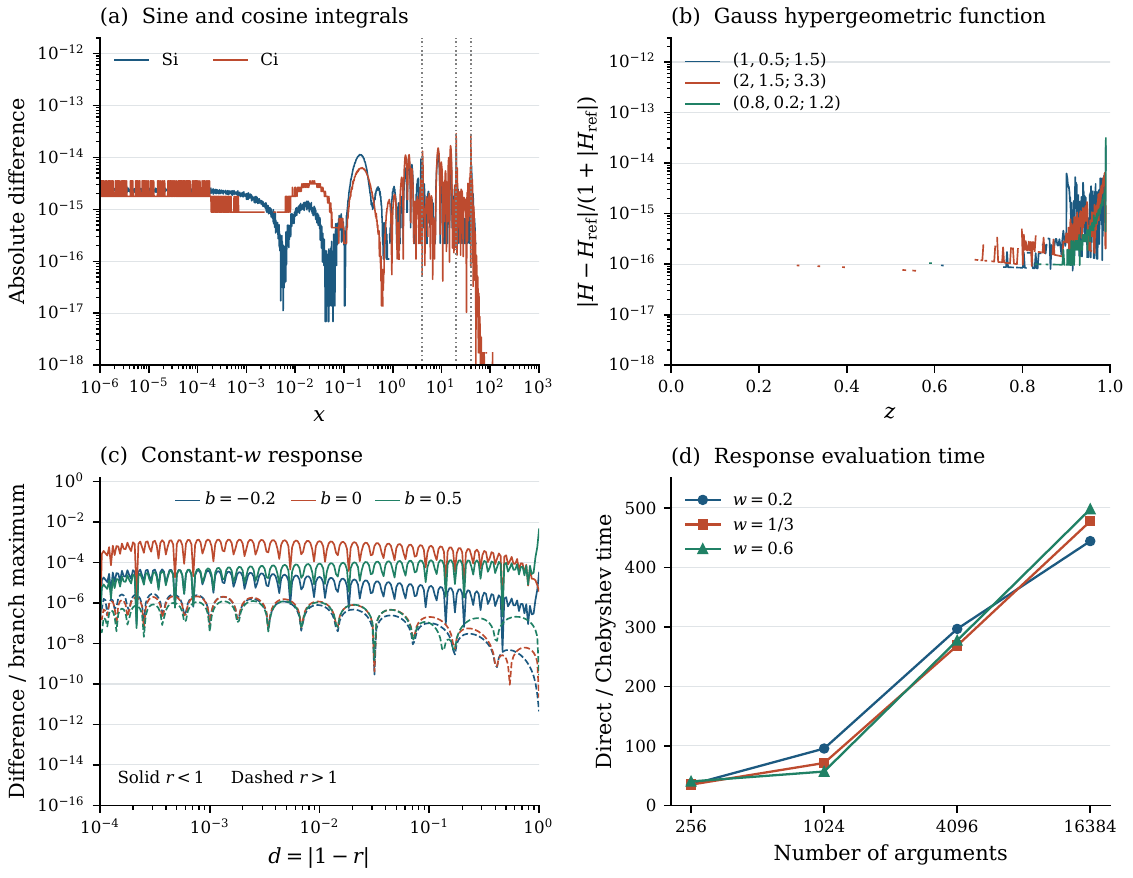}
 \caption{Accuracy and computational cost of the special functions and the constant-$w$ response. (a) Absolute differences between \texttt{SIGWKernels} and \texttt{SciPy} at $3304$ positive arguments. Dotted lines mark the boundaries of the approximation intervals. (b) Differences between the Gauss series and \texttt{SciPy} for $H={}_2F_1(A,B;C;z)$, scaled by $1+|H_{\rm ref}|$, at $801$ arguments for each $(A,B;C)$ shown in the legend. (c) Difference between the interpolated and direct responses, normalised to the maximum direct response on each branch at fixed $b$. Solid and dashed curves correspond to $r<1$ and $r>1$, respectively. Zero differences are omitted in (a)--(c). (d) Ratio of the median times to evaluate $\mathcal F_b$ by direct summation and by Chebyshev interpolation at fixed $w$. Each batch contains equal numbers of points on the two branches, logarithmically spaced in $10^{-2}\leq d\leq1$.}
 \label{fig:sfm-accuracy}
\end{figure}

We first compare the individual functions with \texttt{SciPy} in \cref{fig:sfm-accuracy}(a,b). For $10^{-6}\leq x\leq10^3$, the largest absolute differences in $\operatorname{Si}$ and $\operatorname{Ci}$ are below $1.65\times10^{-14}$ and $2.87\times10^{-14}$, respectively. For the three sets of hypergeometric parameters shown in panel~(b), the scaled difference is below $3.11\times10^{-14}$ over the sampled range $0\leq z\leq0.99$. Closer to unity the iteration limit can be reached before the series has converged.

For the constant-$w$ response we compare the interpolation with the direct calculation using the tighter series settings employed to determine the coefficients. At fixed $b$ we take $241$ points logarithmically spaced in $10^{-4}\leq d\leq1$ on each branch and plot
\begin{equation}
 \epsilon_b(y)= \frac{|\mathcal F_b^{\rm Cheb}(y)-\mathcal F_b^{\rm dir}(y)|} {\max_{y'\in D_\pm}\mathcal F_b^{\rm dir}(y')},
 \label{eq:sfm-error}
\end{equation}
where $D_\pm$ denotes the points sampled on the corresponding branch. This normalisation avoids dividing by a vanishing response. For $b=-0.2,0,0.5$, the largest values of $\epsilon_b$ are $1.11\times10^{-7}$ for $r<1$ and $2.87\times10^{-6}$ for $r>1$ (\cref{fig:sfm-accuracy}(c)).

Finally, \cref{fig:sfm-accuracy}(d) compares the computational cost of the two implementations of $\mathcal F_b$ in \texttt{JAX}. We report the median of $21$ synchronised evaluations on a CPU in double precision, excluding compilation and three warm-up calls. For $16\,384$ arguments and $w=0.2,1/3,0.6$, the Chebyshev expansion reduces the evaluation time of $\mathcal F_b$ by a factor of approximately $450$--$500$ compared with direct summation.

\section{Calibration of the finite-transition background}
\label{app:sk-finite-numerics}
\label{app:sk-background-calibration}

In this appendix, we give the details of the calibration procedure described in \cref{sec:sk-calibration} and compare the reference transition time $\eta_R$ with the time of matter--radiation equality and the parameter $\eta_{\rm RD}$ entering the analytical RD solutions.

To determine $\widetilde\eta_R$, we evaluate the fit of \cref{eq:sk-transition-fit} at two points of the numerical solution, one deep in eMD and the other deep in RD. We take the first point satisfying $\widetilde\rho_m/\widetilde\rho_r>10^6$ and the final point of the background evolution, denoted by $(\widetilde\eta_m,\widetilde a_m)$ and $(\widetilde\eta_\ell,\widetilde a_\ell)$, respectively. Eliminating the normalisation $\widetilde a_R^{\rm fit}$ and requiring $\widetilde\eta_m<\widetilde\eta_R<\widetilde\eta_\ell$ gives
\begin{equation}
 \widetilde\eta_R=\widetilde\eta_\ell- \sqrt{\widetilde\eta_\ell^2- \frac{\widetilde a_\ell}{\widetilde a_m} \widetilde\eta_m^2}.
 \label{eq:sk-calibration-reference-root}
\end{equation}
To determine $\widetilde\eta_{\rm RD}$, we instead use two points in radiation domination, taking the first point satisfying $\widetilde\rho_r/\widetilde\rho_m>10^4$ and the same final point as above. Writing the linear fit as $\widetilde a_{\rm RD}(\widetilde\eta) =\widetilde c_1\widetilde\eta+\widetilde c_0$, we obtain $\widetilde\eta_{\rm RD} =-2\widetilde c_0/\widetilde c_1$.

We first determine the constant decay rate $\widetilde\Gamma_R$ for which the reference fit gives $\widetilde\eta_R=1$. For each $\widetilde\beta>0$, we then fix $\widetilde\Gamma_{\max}=500\widetilde\Gamma_R$ and determine the corresponding $\widetilde\eta_\Gamma$ by imposing the same condition. This amounts to solving
\begin{align}
 F_0(\widetilde\Gamma_R) &=\widetilde\eta_R\bigl( \widetilde\beta=0,\, \widetilde\Gamma_{\max}=2\widetilde\Gamma_R \bigr)-1=0, \nonumber\\
 F_{\widetilde\beta}(\widetilde\eta_\Gamma) &=\widetilde\eta_R\bigl( \widetilde\beta,\widetilde\eta_\Gamma,\, \widetilde\Gamma_{\max}=500\widetilde\Gamma_R \bigr)-1=0, \qquad \widetilde\beta>0.
 \label{eq:sk-calibration-residuals}
\end{align}
At each iteration, we evolve the background and extract $\widetilde\eta_R$ using \cref{eq:sk-calibration-reference-root}. We solve both equations using the TOMS~748 algorithm~\cite{Alefeld:1995}, obtaining $\widetilde\Gamma_R\simeq2.2673$ for the constant-rate case. We note that fixing $\widetilde\eta_R=1$ does not, in general, imply $\widetilde\Gamma(1)=\widetilde\Gamma_R$.

The conversion to physical decay rates follows from the normalisation of the fitted scale factor. In our calibrated units, $\widetilde a_R^{\rm fit}=1$, so that the RD branch of \cref{eq:sk-transition-fit} reads $a_{\rm fit}(\eta)=a_\star(2\eta/\eta_R-1)$. The corresponding Hubble rate at $\eta_R$ is therefore $H_{\rm fit}(\eta_R)=2/(a_\star\eta_R)$. Using \cref{eq:sk-calibration-units} and assigning the temperature $T_R$ to this branch, we obtain
\begin{equation}
 H_{\rm rad}(T_R) =\sqrt{\frac{\pi^2g_{*,R}}{90}}\frac{T_R^2}{M_{\rm Pl}} =\frac{2}{a_\star\eta_R}, \qquad \Gamma=\frac{\widetilde\Gamma}{2}H_{\rm rad}(T_R).
 \label{eq:sk-calibration-rate-conversion}
\end{equation}
As discussed in \cref{sec:sk-spectrum}, $T_R$ need not coincide with the radiation temperature at matter--radiation equality.

\begin{figure}[!t]
 \centering
 \includegraphics[width=\linewidth]
 {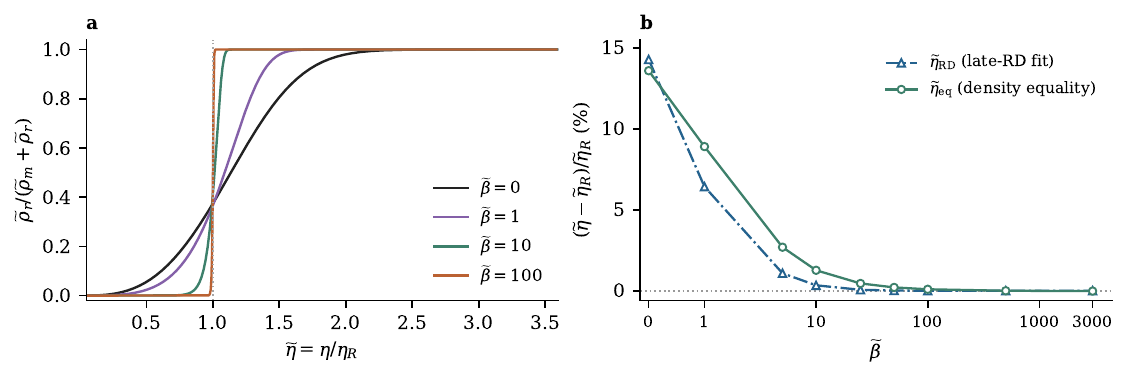}
 \caption{Calibrated backgrounds and characteristic transition times. (a) Evolution of the radiation fraction for four values of $\widetilde\beta$, with the vertical dotted line marking the reference time $\widetilde\eta_R=1$. (b) Fractional differences between the late-RD fit parameter $\widetilde\eta_{\rm RD}$ and the reference time, and between the time of matter--radiation equality $\widetilde\eta_{\rm eq}$ and the reference time, expressed as percentages. The horizontal dotted line marks zero offset. The markers correspond to the numerical solutions and the lines are drawn to guide the eye. The horizontal axis in panel~(b) is linear up to $\widetilde\beta=1$ and logarithmic thereafter.}
 \label{fig:sk-calibrated-backgrounds}
\end{figure}

\Cref{fig:sk-calibrated-backgrounds} illustrates the evolution of the radiation fraction and the dependence of the characteristic times on $\widetilde\beta$. For a constant decay rate, we find $\widetilde\eta_{\rm RD}\simeq1.143$ and $\widetilde\eta_{\rm eq}\simeq1.136$, where $\eta_{\rm eq}$ is defined by $\rho_m(\eta_{\rm eq})=\rho_r(\eta_{\rm eq})$. Both differ from the reference time by approximately $14\%$. As the transition becomes sharper, the three times approach one another. For $\widetilde\beta=100$, both offsets are already below $0.1\%$.

For the nine values of $\widetilde\beta$ shown in \cref{fig:sk-calibrated-backgrounds}, we sample each background at $40\,000$ logarithmically spaced times and determine $\widetilde\eta_{\rm eq}$ by interpolation. As a check of the calibration, we independently evaluate \cref{eq:sk-calibration-reference-root} in its algebraically rationalised form, obtaining $|\widetilde\eta_R-1|<9.2\times10^{-11}$ in all cases. Keeping the decay parameters fixed and doubling the number of sampling points changes $\widetilde\eta_{\rm RD}$ by less than $2.4\times10^{-9}$.

\section{Spectator-curvaton benchmark}
\label{app:curvaton}

To illustrate how a single model can produce enhanced
curvature fluctuations at small scales and a phase of early
matter domination, we consider the stochastic spectator
curvaton corresponding to scenario~1 of
Ref.~\cite{Kumar:2024hsi}. In this scenario, a light
spectator field $\chi$, with $m_\chi\lesssim H_{\rm inf}$
and potential
\begin{equation}
    V(\chi)=\frac12 m_\chi^2\chi^2
    +\frac14\lambda_\chi\chi^4,
\end{equation}
acquires blue-tilted isocurvature fluctuations during
inflation. After inflation, the field remains approximately
frozen until the Hubble rate falls below its effective mass,
at which point it begins to oscillate. Once the oscillations
are dominated by the quadratic term in the potential, the
energy density of the field redshifts as matter. This can
lead to an eMD era, whose onset is associated with the
comoving horizon scale $k_{\rm eMD}$. The field eventually
decays into radiation, restoring radiation domination around
the reference transition time $\eta_R$.\footnote{We model
the decay of $\chi$ phenomenologically using
\cref{eq:sk-decay-physical}, without specifying its
microscopic decay mechanism.}

The potential parameters determine the stochastic
isocurvature spectrum for a specified inflationary Hubble
scale, while the subsequent background evolution and decay
determine its transfer to curvature perturbations and the
duration of eMD. We give a brief overview here and refer
to Ref.~\cite{Kumar:2024hsi} for the full treatment.
The model thus has two ingredients, which we describe in
turn: (1) the production of the perturbations, namely the
transfer of isocurvature to curvature perturbations,
\cref{eq:ktw7}, and the stochastic isocurvature spectrum
generated during inflation, \cref{eq:PS}; and (2) the eMD era driven by the same
field, characterised by its onset scale $k_{\rm eMD}$, its
duration, encoded in $r_{\rm d}$, and its end through the
decay of $\chi$, described by $T_R$ and $\widetilde\beta$.

The curvaton's isocurvature fluctuations are described by
the relative entropy perturbation between $\chi$ and
radiation,
\begin{equation}
    S_\chi\equiv3(\zeta_\chi-\zeta_r).
\end{equation}
When the curvaton behaves as pressureless matter and its
decay is negligible, $S_\chi$ coincides with its fractional
density perturbation $\delta\rho_\chi/\bar\rho_\chi$ on
hypersurfaces of uniform radiation density. Following
Ref.~\cite{Kumar:2024hsi}, we estimate the primordial
isocurvature fluctuations from the potential energy of
the frozen field,
\begin{equation}
    S_\chi\simeq
    \frac{V(\chi)-\langle V(\chi)\rangle}
    {\langle V(\chi)\rangle},
\end{equation}
retaining both the quadratic and quartic terms in the
potential.

The dimensionless isocurvature power spectrum is defined
using the same Fourier convention as the curvature spectrum,
\begin{equation}
    \left\langle S_{\chi,\mathbf q}S_{\chi,\mathbf q'}
    \right\rangle
    =\delta^{(3)}(\mathbf q+\mathbf q')\,
    \frac{2\pi^2}{q^3}\,\mathcal P_S(q).
\end{equation}

Assuming that the inflaton and spectator fluctuations are
uncorrelated, the approximate transfer to curvature
perturbations is given by Eq.~(2.7) of
Ref.~\cite{Kumar:2024hsi},
\begin{equation}
    \mathcal P_\zeta(q)
    =\mathcal P_{\zeta_r}(q)
    +T\bigl(x(q)\bigr)^2\,\mathcal P_S(q),
    \qquad
    T(x)=\frac{x}{4+3x},
    \label{eq:ktw7}
\end{equation}
where $\mathcal P_{\zeta_r}$ is the inflaton contribution.
The transfer variable $x(q)$ is
\begin{equation}
    x(q)=
    \begin{cases}
        r_{\rm d},
        & q\leq k_{\rm d}
        \quad\text{(superhorizon at decay)},\\[3pt]
        r_{\rm d}(k_{\rm d}/q)^2,
        & k_{\rm d}<q\leq k_{\rm eMD}
        \quad\text{(entered during eMD)},\\[3pt]
        r_{\rm d}k_{\rm d}^2/(k_{\rm eMD}q),
        & q>k_{\rm eMD}
        \quad\text{(entered during RD)}.
    \end{cases}
    \label{eq:branches}
\end{equation}

Here $r_{\rm d}\equiv\bar\rho_\chi/\bar\rho_r$ at decay,
and we define $k_{\rm d}\equiv\eta_R^{-1}$, so that
$\widetilde q\equiv q\eta_R=q/k_{\rm d}$. With the
reference fit of \cref{eq:sk-transition-fit},
$a_RH_R=2/\eta_R$, so that $k_{\rm d}=a_RH_R/2$ is half
the comoving horizon scale at decay denoted by $k_{\rm d}$
in Ref.~\cite{Kumar:2024hsi}. We adopt this convention
throughout, including in the calibration of $r_{\rm d}$
below. This shifts the boundary at $q=k_{\rm d}$ in
\cref{eq:branches} by a factor of two relative to
Ref.~\cite{Kumar:2024hsi}, contributing to the
$\mathcal O(1)$ uncertainty discussed at the end of
this appendix.

On the scales relevant to the LISA signal, we neglect the
inflaton contribution,
$\mathcal P_{\zeta_r}\sim2\times10^{-9}$, relative to
the spectator contribution.

The prescription in \cref{eq:ktw7} approximates both the
RD--eMD transition and the decay of $\chi$ as instantaneous,
whereas our GW kernel models a finite-duration decay.
A consistent treatment would evolve the scalar perturbations
from the preceding radiation era, through $\chi$-domination
and into the final radiation era. Here we instead combine
the approximate scalar source with the finite-transition
kernel. Consequently, $\widetilde\beta$ parameterises the
decay history in the GW kernel without recomputing the
scalar source through that history.

For our fiducial benchmark we use
$\widetilde k_{\rm eMD}=48$. We relate $r_{\rm d}$ to
$\widetilde k_{\rm eMD}$ through
\begin{equation}
    r_{\rm d}=0.4708\,\widetilde k_{\rm eMD}^2
    \simeq1085,
\end{equation}
assuming the scaling
$r_{\rm d}\propto\widetilde k_{\rm eMD}^2$ expected
from the growth of $\bar\rho_\chi/\bar\rho_r\propto a$
during the eMD era. We fix the proportionality constant
using the benchmark of Ref.~\cite{Kumar:2024hsi},
$r_{\rm d}=28.94$ at $\widetilde k_{\rm eMD}=7.84$.

We truncate the scalar spectrum at
$k_{\max}=k_{\rm eMD}$, retaining only the contribution
from scalar modes that enter the horizon during or after
the eMD era. Our kernel does not model the onset of eMD
and would otherwise apply the full resonant enhancement
to modes that entered the horizon during the preceding
radiation era. For a fixed kernel, this truncation can
only reduce the GW spectrum, primarily at high frequencies.
However, the evolution of modes entering the horizon
close to the onset of eMD is also affected by the preceding
radiation era, and the corresponding correction to our
prediction could have either sign.

The light field $\chi$ undergoes stochastic superhorizon
evolution during inflation. Introducing the dimensionless
field coordinate $\xi=\chi/H_{\rm inf}$ and the auxiliary
potential
\begin{equation}
    \mathcal V(\xi)\equiv\frac{4\pi^2}{3}
    \left[
        \frac12\frac{m_\chi^2}{H_{\rm inf}^2}\xi^2
        +\frac14\lambda_\chi\xi^4
    \right],
\end{equation}
the equilibrium Fokker--Planck problem can be mapped onto
the Schr\"odinger equation
\begin{equation}
    -\psi_n''+W(\xi)\psi_n=\varepsilon_n\psi_n,
    \qquad
    W(\xi)=[\mathcal V'(\xi)]^2-\mathcal V''(\xi).
    \label{eq:schro}
\end{equation}
Here primes denote derivatives with respect to $\xi$,
$\varepsilon_n\equiv8\pi^2\Lambda_n/H_{\rm inf}$, and
the eigenfunctions are orthonormal under integration
over $\xi$. Each relaxation eigenvalue determines a
spectral tilt,
$2\Lambda_n/H_{\rm inf}=\varepsilon_n/(4\pi^2)$,
and the isocurvature spectrum is given by a sum of
power laws,
\begin{equation}
    \mathcal P_S(q)
    =\frac{2}{\pi}\sum_n g_n^2\,
    \Gamma_{\mathrm E}\!\left(
        2-\frac{2\Lambda_n}{H_{\rm inf}}
    \right)
    \sin\!\left(
        \frac{\pi\Lambda_n}{H_{\rm inf}}
    \right)
    \left(\frac{q}{k_{\rm end}}\right)^{
        2\Lambda_n/H_{\rm inf}}.
    \label{eq:PS}
\end{equation}
In the potential-energy approximation for the stochastic
density fluctuations, the overlap coefficients are
\begin{equation}
    g_n=
    \frac{
        \displaystyle\int_{-\infty}^{\infty}
        \mathrm d\xi\,\psi_n(\xi)\,
        \mathcal V(\xi)\,\psi_0(\xi)
    }{
        \displaystyle\int_{-\infty}^{\infty}
        \mathrm d\xi\,\psi_0^2(\xi)\,\mathcal V(\xi)
    }.
\end{equation}
The ground state $\psi_0\propto e^{-\mathcal V}$ is an
exact zero mode, so that the $n=0$ contribution vanishes
through $\sin(\pi\Lambda_0/H_{\rm inf})$. Odd eigenmodes
have vanishing overlap with the even potential. The
leading nonzero contribution is therefore $n=2$.
We solve \cref{eq:schro} by direct diagonalisation.

We choose $m_\chi^2/H_{\rm inf}^2=0.2$ and
$\lambda_\chi=0.1$, with
$k_{\rm end}=4.6\times10^{22}\,\mathrm{Mpc}^{-1}$,
where $k_{\rm end}=a_{\rm end}H_{\rm inf}$ is the
comoving horizon scale at the end of inflation. The
leading eigenmode gives an isocurvature tilt
$n_S\equiv\mathrm d\ln\mathcal P_S/\mathrm d\ln q
\simeq0.3671$.

For our fiducial benchmark we retain the eMD onset scale
of scenario~1,
$k_{\rm eMD}=6.0\times10^{12}\,\mathrm{Mpc}^{-1}$
\cite{Kumar:2024hsi}, but lengthen the eMD era to
$\widetilde k_{\rm eMD}=48$. This places the decay at
$k_{\rm d}=1.25\times10^{11}\,\mathrm{Mpc}^{-1}$,
corresponding to $T_R=14.55\,\mathrm{TeV}$, where
\cref{eq:PS} gives
$\mathcal P_S(k_{\rm d})=3.5\times10^{-5}$.
The four-year signal-to-noise ratio in LISA is
approximately $90$.

The estimated density perturbation at reheating for the
mode $k_{\rm eMD}$ is $\delta(\eta_R)=0.97$, placing
the benchmark close to the limit of validity of linear
perturbation theory. At
$k_{\rm piv}=0.05\,\mathrm{Mpc}^{-1}$, the curvaton
contribution accounts for $5\%$ of the observed curvature
power, while $\mathcal P_\zeta$ peaks at
$\simeq7\times10^{-6}$.

For PBH formation during the eMD era, we use the
matter-domination formation fraction
$\beta_{\rm PBH}\simeq0.056\,\sigma_H^5$ of
Ref.~\cite{Harada:2016mhb}, where
$\sigma_H=\tfrac25\mathcal P_\zeta^{1/2}$ is the
rms density perturbation at horizon entry, evaluated
at the peak of $\mathcal P_\zeta$. This estimate neglects
the suppression due to angular momentum and the finite
duration of the eMD era. We obtain
$f_{\rm PBH}\lesssim4\times10^{-3}$ for masses
$M\sim5\times10^{20}\,$g.

We stress that the overall normalisation of
$\Omega_{\rm GW}$ carries an unquantified, plausibly
$\mathcal O(1)$, uncertainty. The tensor source neglects
the relative velocity perturbation between matter and
radiation, the scalar transfer in \cref{eq:ktw7} treats
both transitions as instantaneous, and the scalar
spectrum is truncated above $k_{\rm eMD}$. Furthermore,
at $\delta(\eta_R)\simeq1$, non-linear corrections
may themselves be of order unity.

An overall rescaling of $\Omega_{\rm GW}$ can be
absorbed into $\mathcal P_S(k_{\rm d})$ without
changing the spectral shape. We therefore expect the
constraints on $T_R$, $\widetilde k_{\rm eMD}$ and
$\widetilde\beta$ to be less sensitive to an overall
normalisation uncertainty than to a frequency-dependent
correction. We leave a consistent treatment of these
effects to future work.

\section{Full posterior distributions}
\label{app:full_corners}

\begin{figure}[!t]
    \centering
    \includegraphics[width=\linewidth]{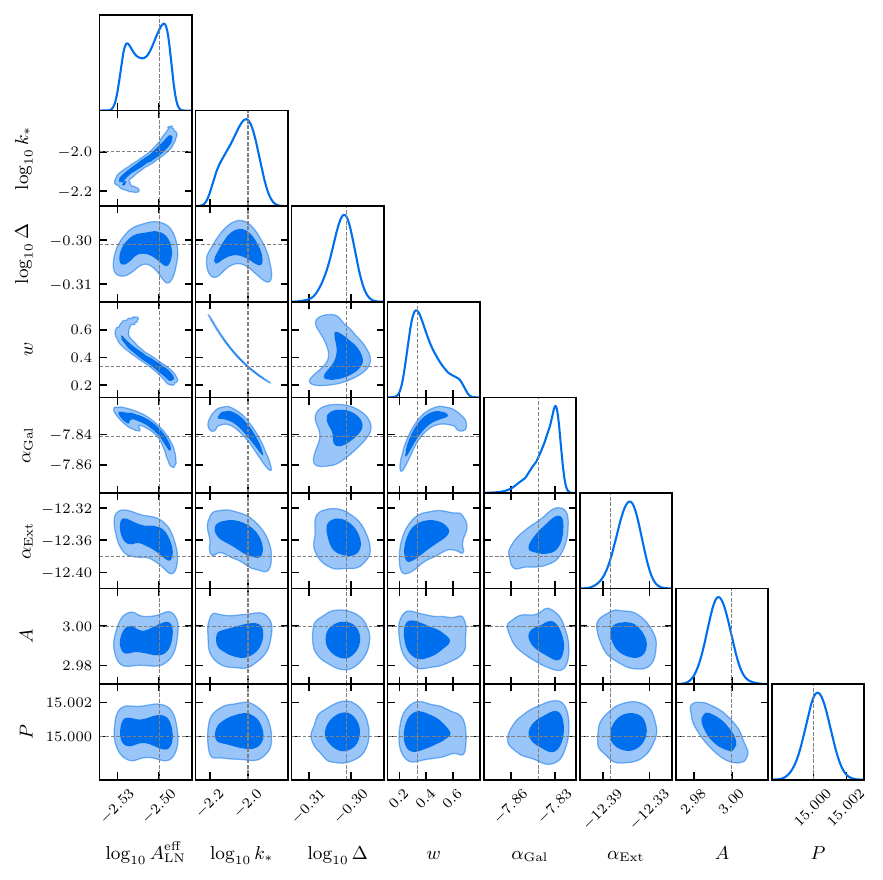}
    \caption{Full posterior for the quieter constant-$w$ injection of \cref{fig:quiet_vs_loud}. The $(w,\log_{10}k_*)$ ridge is the same as in the signal-only corner and is not affected by the nuisance parameters. The effective amplitude is anti-correlated with the galactic foreground, because the galactic confusion noise covers the infrared side of the peak, and more weakly with the extragalactic one. The noise amplitudes are nearly uncorrelated with the signal.}
    \label{fig:full_constw}
\end{figure}

\begin{figure}[!t]
    \centering
    \includegraphics[width=\linewidth]{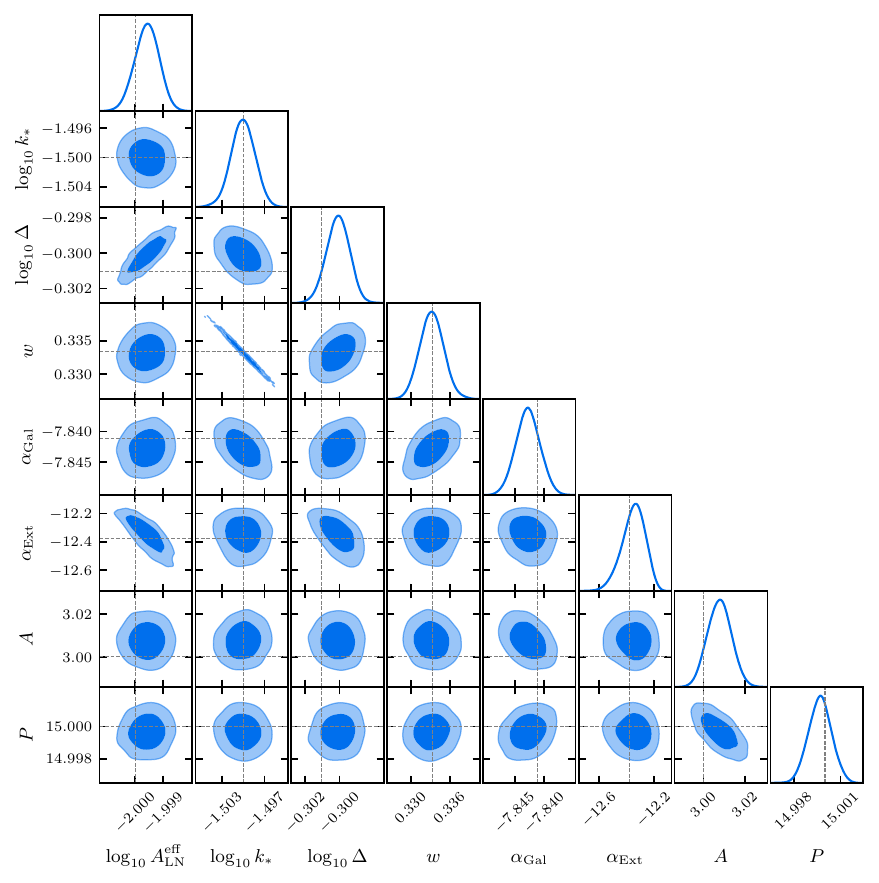}
    \caption{As \cref{fig:full_constw}, for the louder constant-$w$ injection. Since the signal now exceeds the galactic foreground over most of its band, the effective amplitude trades off instead against the extragalactic foreground, which has the same spectral slope as the infrared tail of the signal. The equation of state correlates mildly with the galactic amplitude. The noise amplitudes are again nearly uncorrelated with the signal.}
    \label{fig:full_constw_loud}
\end{figure}

\begin{figure}[!t]
    \centering
    \includegraphics[width=\linewidth]{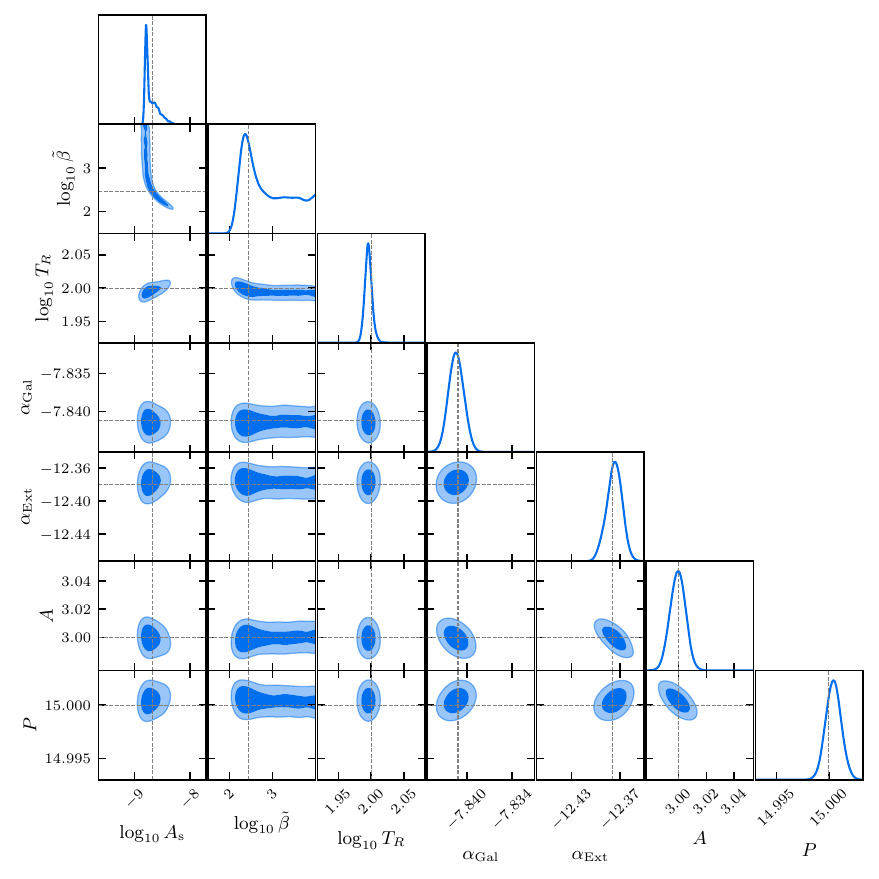}
    \caption{Full posterior for the finite eMD--RD transition with the cutoff scale-invariant source of \cref{fig:pearce}. The foreground and noise amplitudes are recovered essentially independently of the signal parameters. The transition speed parameter $\log_{10}\widetilde\beta$ is only constrained from below.}
    \label{fig:full_pearce}
\end{figure}

\begin{figure}[!t]
    \centering
    \includegraphics[width=\linewidth]{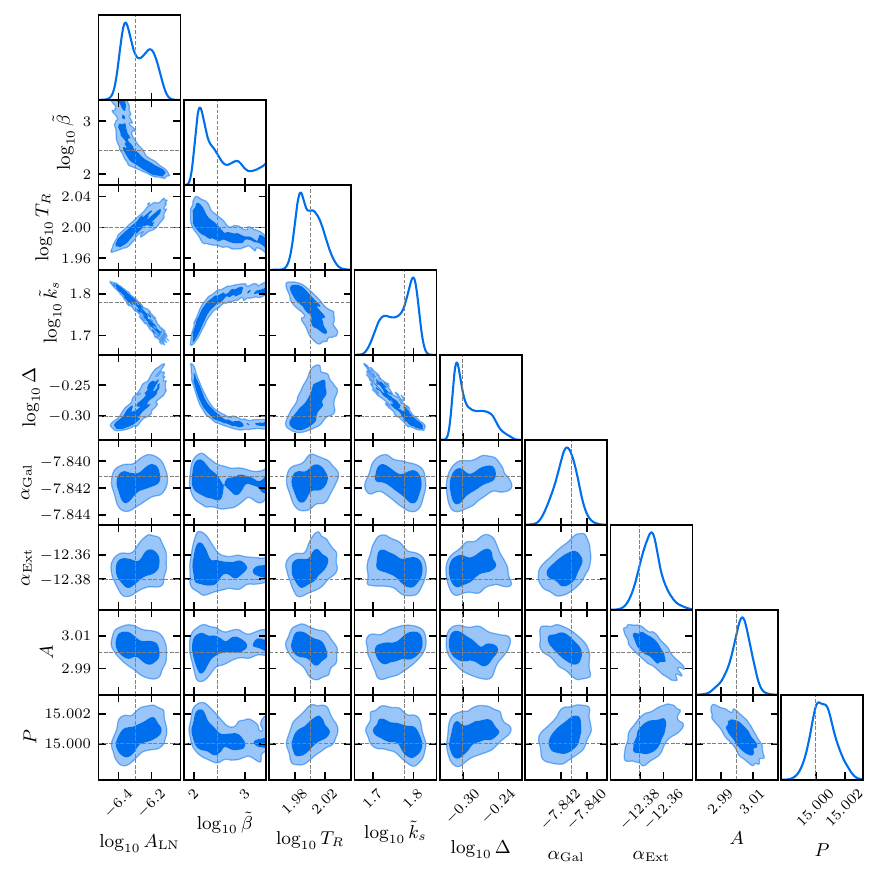}
    \caption{Full posterior for the log-normal source with a finite eMD--RD transition of \cref{fig:lognormal}. The nuisance parameters correlate moderately with the signal, most strongly the noise amplitudes with $\log_{10}A_{\rm LN}$, since this loud signal is comparable to the instrumental noise near its peak. Similarly to the cutoff scale-invariant source, $\log_{10}\widetilde\beta$ is only constrained from below, saturating the prior towards the instantaneous-transition limit.}
    \label{fig:full_lognormal}
\end{figure}

\begin{figure}[!t]
    \centering
    \includegraphics[width=\linewidth]{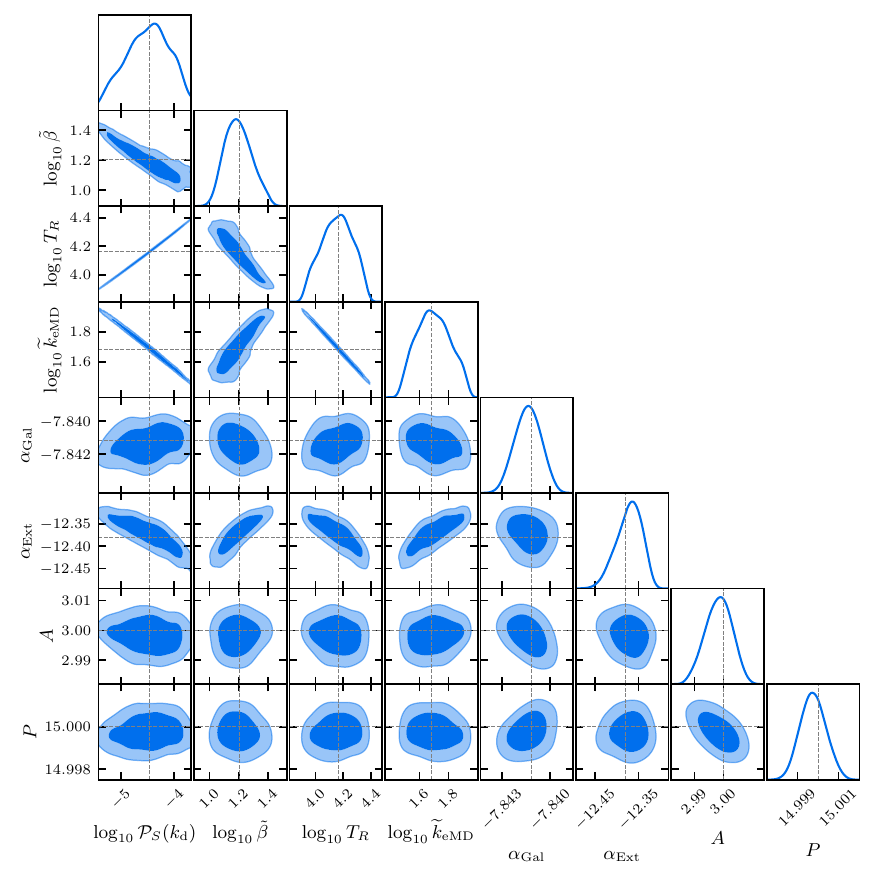}
    \caption{Full posterior for the curvaton injection of \cref{fig:curvaton}. The transition speed parameter $\widetilde\beta$ is strongly correlated with the extragalactic foreground amplitude, whose power-law slope is similar to that of the signal tail that is sensitive to $\widetilde\beta$. The galactic foreground and the noise amplitudes are nearly uncorrelated with the signal. The strongly degenerate $(\mathcal P_S,T_R,\widetilde k_{\rm eMD})$ direction is the one discussed in \cref{sec:res-curvaton}.}
    \label{fig:full_curvaton}
\end{figure}

The corner plots in \cref{sec:results} show the marginal
posterior distributions of the signal parameters.
\Cref{fig:full_constw,fig:full_constw_loud,fig:full_pearce,fig:full_lognormal,fig:full_curvaton}
show the full posterior distributions, including the
foreground amplitudes $\alpha_{\rm Gal}$ and
$\alpha_{\rm Ext}$ and the instrumental noise amplitudes
$A$ and $P$. The two-dimensional contours enclose the
$68\%$ and $95\%$ credible regions, and the dashed lines
indicate the injected values. We express $T_R$ in GeV.
For the constant-$w$ injections, we obtain the posterior
distributions from the Metropolis--Hastings chains, while
for the finite transitions we sample the trained
\texttt{GPry} surrogates.

\newpage
\clearpage
\bibliographystyle{JHEP}
\bibliography{biblio}

\end{document}